\documentclass[a4paper,11pt]{article}
\usepackage{jheppub}
\usepackage{booktabs,longtable,array,multicol}
\makeatletter
\def\LT@makecaption#1#2#3{\LT@mcol\LT@cols c{\hbox to\z@{\hss\parbox[t]\LTcapwidth{\sbox\@tempboxa{#1{#2\textbf{.} }#3}\ifdim\wd\@tempboxa>\hsize #1{#2\textbf{.} }#3\else\hbox to\hsize{\hfil\box\@tempboxa\hfil}\fi\endgraf\vskip\baselineskip}\hss}}}
\makeatother
\usepackage{xcolor}
\usepackage{tikz}
\usetikzlibrary{decorations.markings}
\newcommand{\Z}[1]{\mathbb{Z}_{#1}}

\title{One-loop scotogenic models with a $\mathbb{Z}_N$ symmetry}
\author[a]{Carlos E.~Yaguna,}
\author[b]{Óscar Zapata}
\affiliation[a]{Escuela de Física, Universidad Pedagógica y Tecnológica de Colombia,\\Avenida Central del Norte \# 39-115, Tunja, Colombia}
\affiliation[b]{Instituto de Física, Universidad de Antioquia,\\Calle 70 \# 52-21, Apartado Aéreo 1226, Medellín, Colombia}
\emailAdd{carlos.yaguna@uptc.edu.co}
\emailAdd{oalberto.zapata@udea.edu.co}

\abstract{Neutrino masses and dark matter are two of the clearest indications of physics beyond the Standard Model. Scotogenic models account for both: neutrino masses are generated radiatively by new particles that are charged under a symmetry, which also stabilizes the dark matter. We classify one-loop scotogenic models for Majorana neutrino masses in which this symmetry is an unbroken $\Z{N}$, with $3\le N\le8$, instead of the usual $\Z2$, and the new fields are up to five $SU(2)$ singlets and doublets. We find 378 field contents with viable dark matter; with one copy of each field, 212 of them give at least two massive neutrinos. Unlike a $\Z2$, a $\Z{N}$ allows neutrino masses to arise from loops with Dirac fermions, in which the $\Z{N}$ charge flows unbroken around the loop. For odd $N$ this is the only possibility, and with one copy of each field it leaves the lightest neutrino massless at one loop. The dark sector displays features that a single $\Z2$ does not allow: in most models the dark matter necessarily contains a particle that does not take part in neutrino masses, many models have semi-annihilations that produce a monochromatic neutrino, and up to four dark matter particles can be stable. We give benchmark models for each $N$ and the complete catalog, with the main features of each model, also as an interactive file. To our knowledge, most of these models have not been studied before, so the catalog provides a starting point for exploring new scenarios that link neutrino masses and dark matter.
}


\begin{document}
\maketitle

\section{Introduction}
Scotogenic models explain neutrino masses and dark matter (DM) with a single ingredient: the particles that run in the neutrino mass loop are charged under a symmetry, under which the SM is neutral and which makes the lightest of the new particles stable~\cite{Tao:1996vb, Ma:2006km}. In the vast majority of them the symmetry is a $\Z2$. One-loop~\cite{Restrepo:2013aga} and two-loop~\cite{Simoes:2017kqb} $\Z2$ scotogenic models have been classified systematically, building on the diagrammatic classification of the Weinberg operator~\cite{Bonnet:2012kz,AristizabalSierra:2014wal,Cepedello:2018rfh} (see~\cite{Cai:2017jrq} for a review). The phenomenology of the scotogenic model and of its variants, including lepton flavor violation~\cite{Toma:2013zsa,Vicente:2014wga}, feebly interacting DM and long-lived particles~\cite{Molinaro:2014lfa,Hessler:2016kwm}, singlet--doublet fermion DM~\cite{Restrepo:2015ura,Esch:2018ccs} and generalizations with several inert doublets and singlet fermions~\cite{Escribano:2020iqq}, has been studied extensively.

Larger discrete symmetries in radiative neutrino mass models were studied in ref.~\cite{Farzan:2012ev}, which derived conditions on the dark charges and on the topology of the diagrams that forbid lower-order contributions to neutrino masses, and discussed the implications for DM, including several stable particles. Other works have used larger dark symmetries in specific constructions. On the neutrino side these include Ma's $\Z3$ model with two-loop neutrino masses~\cite{Ma:2007gq,Aoki:2014cja,Ding:2016wbd}, a one-loop $\Z3$ model with two inert doublets and Dirac singlet fermions~\cite{Okada:2020oxh,Herms:2023cyy}, the generalized scotogenic model with a $U(1)$ or $\Z{N}$ dark symmetry~\cite{Hagedorn:2018spx}, gauged $U(1)$ scotogenic models~\cite{deBoer:2023phz}, $\Z4$ models in which the symmetry is spontaneously broken to $\Z2$~\cite{Ahriche:2020pwq,delaVega:2024tuu,Kim:2024cwp,Kim:2025zrs,Jobu:2025tto}, radiative seesaw models with several DM particles stabilized by $\Z2\times\Z2'$~\cite{Aoki:2012ub,Aoki:2014lha,Aoki:2017eqn}, and Dirac neutrino models with a $\Z{N}$ lepton number~\cite{CentellesChulia:2019xky}. The dark symmetry can also arise as a residual $\Z{2n}$ subgroup of $U(1)_{B-L}$, under which the Standard Model (SM) leptons are then charged~\cite{CentellesChulia:2019gic}. On the DM side, a $\Z{N}$, which may be the remnant of a broken gauge symmetry~\cite{Krauss:1988zc,Batell:2010bp}, brings semi-annihilations~\cite{DEramo:2010keq,Belanger:2012zr,Belanger:2014bga} and can stabilize several DM particles at once~\cite{Batell:2010bp,Yaguna:2019cvp,Belanger:2020hyh,Yaguna:2021vhb,Belanger:2022esk,Yaguna:2021rds,Ho:2022erb}, with conversions and asymmetries among them affecting their relic abundances~\cite{Zurek:2008qg,BasiBeneito:2022qxd}. A systematic classification of the field contents that realize scotogenic models with an exact $\Z{N}$ dark symmetry and viable DM is, however, still lacking, and the implications of such a symmetry for the neutrino mass spectrum and for the number and nature of the stable particles remain largely unexplored.

We provide this classification for one-loop Majorana neutrino masses, for all models with an unbroken $\Z{N}$, $3\le N\le8$, and up to five new singlet and doublet multiplets. On the neutrino side, a $\Z{N}$ allows, besides the mechanism of $\Z2$ scotogenic models, the generalized scotogenic mechanism~\cite{Hagedorn:2018spx}, in which neutrino masses arise from loops with Dirac fermions and the $\Z{N}$ charge flows unbroken around the loop. For odd $N$ this is the only mechanism and, with one copy of each field, the lightest neutrino is massless at one loop, so that oscillation data fix the sum of neutrino masses and the range of the effective Majorana mass. With five multiplets the two mechanisms can coexist under a $\Z4$ or $\Z6$, giving three massive neutrinos. On the DM side, $\Z{N}$ models display features that a single $\Z2$ does not allow: Dirac fermion DM in the loop~\cite{Hagedorn:2018spx}, DM that necessarily contains a particle outside the loop, semi-annihilations that produce monochromatic neutrinos and up to four stable DM particles. Fields outside the loop also provide long-lived dark particles and natural freeze-in candidates, which in $\Z2$ models arise from the loop fields themselves~\cite{Molinaro:2014lfa,Hessler:2016kwm}.

Section~\ref{sec:framework} defines the framework, and section~\ref{sec:numass} describes the two neutrino mass mechanisms and the ultraviolet origin of the $\Z{N}$. Section~\ref{sec:dm} describes the dark sector, section~\ref{sec:overview} gives an overview of the 378 models, section~\ref{sec:bench} discusses one or two benchmark models for each $N$, and section~\ref{sec:byN} surveys the models for each value of $N$. We conclude in section~\ref{sec:conclusions}. Appendix~\ref{app:method} describes the method, appendix~\ref{app:cat34} contains the catalog of models with three and four fields and appendix~\ref{app:cat5} that of models with five fields, and appendix~\ref{app:excluded} lists the models with a stable doublet without mass splitting. The catalog is also provided as an interactive file attached to this article: it lists the features of each model, identifies a given field content up to equivalent charge assignments, and exports the data in machine-readable form (JSON and CSV).

\section{Framework}
\label{sec:framework}
We extend the SM by a set of new multiplets, all charged under an unbroken $\Z{N}$ under which the SM fields are neutral. A field $X_q$ transforms as $X_q\to\omega^q X_q$, with $\omega=e^{2\pi i/N}$; we call $q$, defined modulo $N$, the dark charge of $X$. The new fields are
\begin{itemize}
\item scalars: inert doublets $\eta_q\sim(\mathbf 2,1/2)$, complex singlets $S_q\sim(\mathbf 1,0)$ and real singlets $s_{N/2}$;
\item fermions: vector-like doublets $F_q\sim(\mathbf 2,-1/2)$, Dirac singlets $\psi_q\sim(\mathbf 1,0)$ and Majorana singlets $\chi_{N/2}$.
\end{itemize}
Real scalars and Majorana fermions can only carry the charge $q=N/2$. Since $S_q^*$ and $\psi_q^c$ carry charge $-q$, the labels $q$ and $N-q$ are equivalent for $S$ and $\psi$, but not for $\eta$ and $F$, whose conjugates have opposite hypercharge. Charge assignments related by a common rescaling $q_X\to a\,q_X\pmod N$ with $\gcd(a,N)=1$, which only relabels the elements of $\Z{N}$, describe the same model; we count each such class once and list one representative. All these fields have neutral components, so all of them are potential DM candidates. We restrict the new fields to these $SU(2)$ singlets and doublets, the multiplets of the minimal scotogenic models, and do not consider charged singlets, which cannot be DM, or larger multiplets such as triplets. We also restrict the symmetry to $3\le N\le8$, a range with odd and even $N$, the factorizable $\Z6\simeq\Z2\times\Z3$ and up to four charge classes. Larger $N$ also admit models with four or five fields, such as $\Z9$: $S_1S_3\eta_4\eta_5\psi_4$ and $\Z{12}$: $S_1S_3\chi_6\eta_6$, but no new one-loop mechanism, since the two mechanisms of section~\ref{sec:numass} exhaust the possibilities for any $N$.

We consider all renormalizable, gauge- and $\Z{N}$-invariant interactions with generic couplings, and a single copy of each multiplet. A field content is accepted if:
\begin{enumerate}
\item $\Z{N}$ acts faithfully on it, i.e.\ no element other than the identity leaves all new fields invariant (equivalently, $N$ and the charges have no common divisor larger than 1), and the full symmetry of the renormalizable Lagrangian acting on the new fields is exactly $\Z{N}$, with no accidental $U(1)$ or additional discrete factor;
\item the Weinberg operator $(LH)^2$ is not forbidden by any symmetry of the Lagrangian, a necessary condition for Majorana neutrino masses;
\item the leading contribution to neutrino masses arises at one loop. Since the SM fields are neutral, every line of such a loop carries dark charge, so the loop is \emph{scotogenic}: no SM field propagates inside it, and both lepton doublets attach to vertices involving new fields.
\end{enumerate}
The first condition ensures that each model is classified under the symmetry that actually acts on its dark sector: if $\Z{N}$ did not act faithfully, a smaller $\Z{M}$ would (for instance, $\Z4$ acting only on fields of charge 2 is a $\Z2$), and if the Lagrangian had a larger symmetry, the stability of the dark particles and the structure of neutrino masses would be set by that symmetry instead. We assume that the $\Z{N}$ is not broken by the vacuum, so that the new fields do not acquire vacuum expectation values and tree-level contributions to neutrino masses are absent. This assumption restricts the parameters: sizable trilinear couplings, such as $\mu_3S^3$ or $\mu\,S(\eta^\dagger H)$, can create deeper minima that break $\Z{N}$ or electric charge, and must be checked in each model.

The fields of a model that belong to a minimal subset generating neutrino masses at one loop are called \emph{loop fields}; we refer to the minimal subsets as the \emph{neutrino loops} of the model. Other fields can still enter one-loop diagrams by mixing with loop fields: in 53 models a complex or real singlet scalar with the charge of a loop doublet mixes with it through trilinear couplings and adds contributions with topology T1-1; in 47 of them T3 is the only other topology. The fields that appear in no one-loop diagram for the dimension-five Weinberg operator are called \emph{spectators}. Spectators are present in all but 15 of the 378 models (section~\ref{sec:numass}).

The new fields also provide the DM: the lightest state of each dark charge is stable unless it can decay into lighter states with the same total charge. We call a DM candidate \emph{viable} if it is electrically neutral and can satisfy direct detection limits even if it accounts for all of the DM. Singlet scalars and fermions can always satisfy these limits~\cite{Silveira:1985rk,McDonald:1993ex,Burgess:2000yq}. An inert doublet or a vector-like doublet of charge $N/2$ is viable if its neutral component is split into two real or Majorana states, by a coupling of the type $\lambda_5(H^\dagger\eta)^2$ or, for $F$, by mixing with a Majorana singlet, with a splitting large enough to forbid inelastic scattering through $Z$ exchange (typically more than about 100~keV, depending on the target nucleus and the DM velocity), as in the inert doublet model~\cite{Deshpande:1977rw,Barbieri:2006dq,LopezHonorez:2006gr} and in singlet--doublet fermion DM~\cite{Mahbubani:2005pt,Cohen:2011ec}. For $q\neq N/2$ no such splitting is allowed: a doublet then enters the DM only through its mixing with a singlet of the same spin and charge, e.g.\ through $\mu\,S(\eta^\dagger H)$. The resulting Dirac or complex state couples to the $Z$ through its doublet admixture and is viable only if it is mostly singlet; a mostly-doublet state behaves like a doublet without mass splitting, which can at most be a strongly subdominant component (see below).\footnote{In the generalized mechanism of section~\ref{sec:numass} the neutral components of $\eta_q$ and $\eta_{-q}^*$, which carry the same charge, mix through $\lambda(H^\dagger\eta_q)(H^\dagger\eta_{-q})$. The $Z$ coupling of the lighter eigenstate is proportional to $\cos2\theta$, with $\theta$ the mixing angle, and vanishes only for maximal mixing, which requires the diagonal mass-squared entries of the two neutral states to be degenerate to a precision far below $\lambda v^2$; the two eigenstates must then also be split enough to forbid inelastic scattering through $Z$ exchange. We do not consider this fine-tuned possibility.} Viability in this sense only excludes unsuppressed tree-level $Z$ exchange; the relic abundance, the remaining direct detection signals and lepton flavor violation constrain the parameters of each model and are left to dedicated studies. A model is viable if, for some ordering of the masses, all its stable states are viable. For each viable model we give the maximal number $k_{\max}$ of simultaneously stable DM particles.

Our viability requirement may exclude phenomenologically acceptable models. A doublet without mass splitting scatters on nuclei through $Z$ exchange and cannot be the dominant DM, but in multi-component scenarios it can survive as a strongly subdominant species, because processes involving the other DM particles or SM states, such as semi-annihilations, can suppress its relic density exponentially~\cite{Yaguna:2021rds,Dominguez:2024gxh}. We do not rely on this possibility, and list in appendix~\ref{app:excluded} the models excluded only by this requirement. We also discard five $\Z6$ models in which a Majorana singlet has no renormalizable interaction other than its mass term, and would be stable but decoupled.

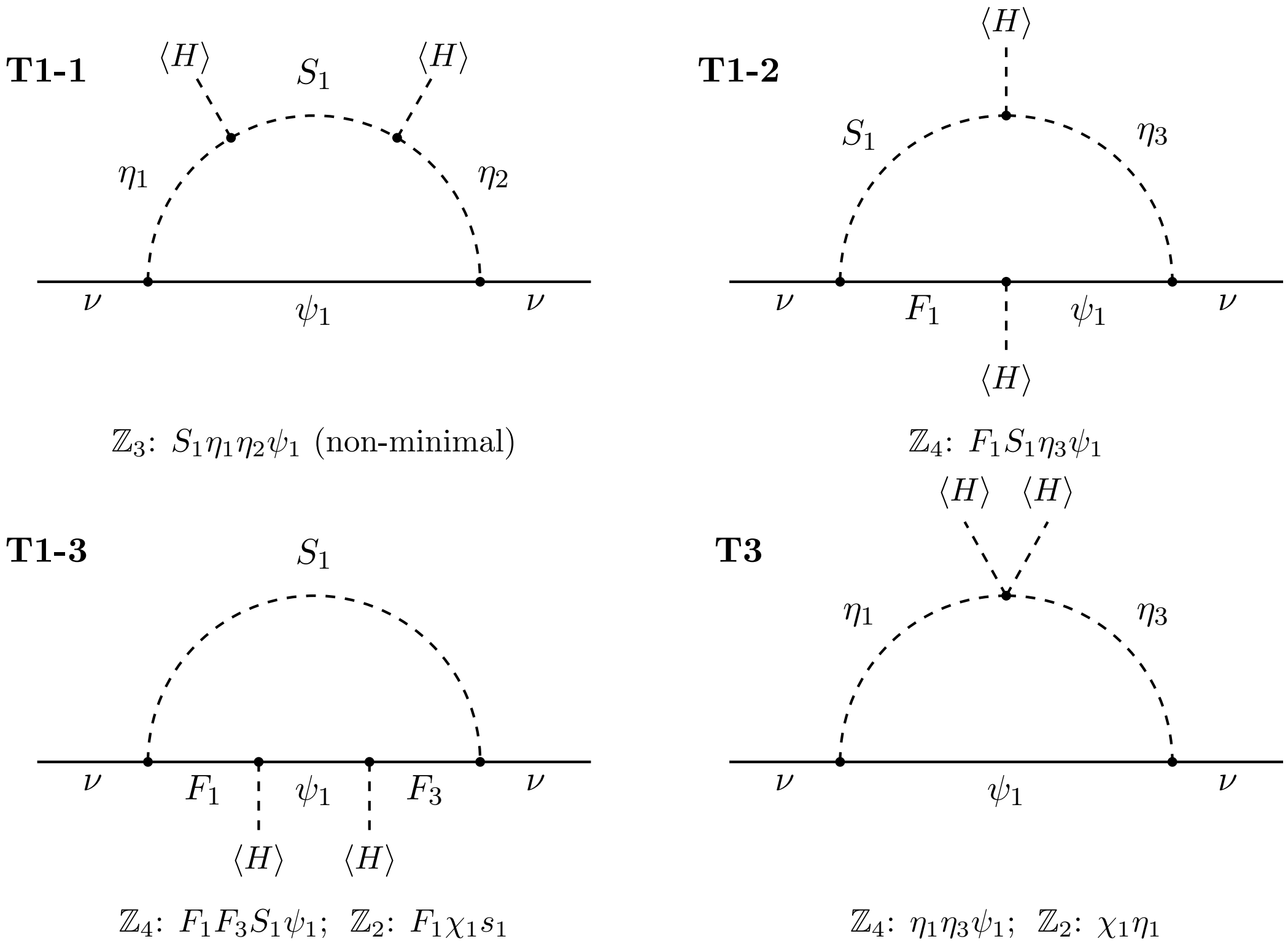
\begin{figure}[t]
\centering
\resizebox{0.92\textwidth}{!}{\begin{tikzpicture}[>=latex,
  fermion/.style={thick,postaction={decorate},decoration={markings,mark=at position 0.55 with {\arrow{latex}}}},
  plain/.style={thick}, scalar/.style={thick,dashed}]
\begin{scope}[shift={(0,0)}]
\coordinate (a) at (-1.8,0); \coordinate (b) at (1.8,0);
\draw[thick] (-3.0,0) -- node[below]{$\nu$} (a); \draw[thick] (3.0,0) -- node[below]{$\nu$} (b);
\draw[plain] (-1.80,0) -- node[below]{$\psi_1$} (1.80,0);
\draw[scalar] (180.0:1.8) arc (180.0:120.0:1.8); \node at (150.0:2.25) {$\eta_1$};
\draw[scalar] (120.0:1.8) arc (120.0:60.0:1.8); \node at (90.0:2.25) {$S_1$};
\draw[scalar] (60.0:1.8) arc (60.0:0.0:1.8); \node at (30.0:2.25) {$\eta_2$};
\fill (120.0:1.8) circle (1.5pt); \draw[scalar] (120.0:1.8) -- (120.0:2.6) node[pos=1.25]{\small $\langle H\rangle$};
\fill (60.0:1.8) circle (1.5pt); \draw[scalar] (60.0:1.8) -- (60.0:2.6) node[pos=1.25]{\small $\langle H\rangle$};
\fill (a) circle (1.5pt); \fill (b) circle (1.5pt);
\node[font=\bfseries] at (-2.9,2.3) {T1-1};
\node at (0,-1.75) {\small $\Z3$: $S_1\eta_1\eta_2\psi_1$ (non-minimal)};
\end{scope}
\begin{scope}[shift={(7.5,0)}]
\coordinate (a) at (-1.8,0); \coordinate (b) at (1.8,0);
\draw[thick] (-3.0,0) -- node[below]{$\nu$} (a); \draw[thick] (3.0,0) -- node[below]{$\nu$} (b);
\draw[plain] (-1.80,0) -- node[below]{$F_1$} (0.00,0);
\draw[plain] (0.00,0) -- node[below]{$\psi_1$} (1.80,0);
\fill (0.00,0) circle (1.5pt); \draw[scalar] (0.00,0) -- (0.00,-0.75) node[below]{\small $\langle H\rangle$};
\draw[scalar] (180.0:1.8) arc (180.0:90.0:1.8); \node at (135.0:2.25) {$S_1$};
\draw[scalar] (90.0:1.8) arc (90.0:0.0:1.8); \node at (45.0:2.25) {$\eta_3$};
\fill (90.0:1.8) circle (1.5pt); \draw[scalar] (90.0:1.8) -- (90.0:2.6) node[pos=1.25]{\small $\langle H\rangle$};
\fill (a) circle (1.5pt); \fill (b) circle (1.5pt);
\node[font=\bfseries] at (-2.9,2.3) {T1-2};
\node at (0,-1.75) {\small $\Z4$: $F_1S_1\eta_3\psi_1$};
\end{scope}
\begin{scope}[shift={(0,-5.2)}]
\coordinate (a) at (-1.8,0); \coordinate (b) at (1.8,0);
\draw[thick] (-3.0,0) -- node[below]{$\nu$} (a); \draw[thick] (3.0,0) -- node[below]{$\nu$} (b);
\draw[plain] (-1.80,0) -- node[below]{$F_1$} (-0.60,0);
\draw[plain] (-0.60,0) -- node[below]{$\psi_1$} (0.60,0);
\draw[plain] (0.60,0) -- node[below]{$F_3$} (1.80,0);
\fill (-0.60,0) circle (1.5pt); \draw[scalar] (-0.60,0) -- (-0.60,-0.75) node[below]{\small $\langle H\rangle$};
\fill (0.60,0) circle (1.5pt); \draw[scalar] (0.60,0) -- (0.60,-0.75) node[below]{\small $\langle H\rangle$};
\draw[scalar] (180.0:1.8) arc (180.0:0.0:1.8); \node at (90.0:2.25) {$S_1$};
\fill (a) circle (1.5pt); \fill (b) circle (1.5pt);
\node[font=\bfseries] at (-2.9,2.3) {T1-3};
\node at (0,-1.75) {\small $\Z4$: $F_1F_3S_1\psi_1$;\ \ $\Z2$: $F_1\chi_1s_1$};
\end{scope}
\begin{scope}[shift={(7.5,-5.2)}]
\coordinate (a) at (-1.8,0); \coordinate (b) at (1.8,0);
\draw[thick] (-3.0,0) -- node[below]{$\nu$} (a); \draw[thick] (3.0,0) -- node[below]{$\nu$} (b);
\draw[plain] (-1.80,0) -- node[below]{$\psi_1$} (1.80,0);
\draw[scalar] (180.0:1.8) arc (180.0:90.0:1.8); \node at (135.0:2.25) {$\eta_1$};
\draw[scalar] (90.0:1.8) arc (90.0:0.0:1.8); \node at (45.0:2.25) {$\eta_3$};
\fill (90.0:1.8) circle (1.5pt);
\draw[scalar] (90:1.8) -- ++(-0.45,0.8) node[above]{\small $\langle H\rangle$}; \draw[scalar] (90:1.8) -- ++(0.45,0.8) node[above]{\small $\langle H\rangle$};
\fill (a) circle (1.5pt); \fill (b) circle (1.5pt);
\node[font=\bfseries] at (-2.9,2.3) {T3};
\node at (0,-1.75) {\small $\Z4$: $\eta_1\eta_3\psi_1$;\ \ $\Z2$: $\chi_1\eta_1$};
\end{scope}
\end{tikzpicture}}
\caption{The four genuine one-loop topologies for neutrino masses~\cite{Bonnet:2012kz,Restrepo:2013aga}, labeled with the fields of example models (solid: dark fermions, dashed: dark scalars).}
\label{fig:oneloop}
\end{figure}

\section{Neutrino masses at one loop}
\label{sec:numass}
Requirement 3 restricts us to one-loop neutrino masses, which can arise through four genuine topologies, T1-1, T1-2, T1-3 and T3 in the notation of refs.~\cite{Bonnet:2012kz,Restrepo:2013aga}, shown in figure~\ref{fig:oneloop}. In all of them the two lepton doublets attach to the loop at two vertices joined by a fermion line and by a scalar line, and the topologies differ in how the two Higgs fields attach: both to the scalar line through cubic vertices (T1-1), one to each line (T1-2), both to the fermion line (T1-3), or to the scalar line through a single quartic vertex (T3).

\begin{figure}[t]
\centering
\resizebox{0.92\textwidth}{!}{\begin{tikzpicture}[>=latex,
  fwd/.style={thick,postaction={decorate},decoration={markings,mark=at position 0.55 with {\arrow{latex}}}},
  bwd/.style={thick,postaction={decorate},decoration={markings,mark=at position 0.55 with {\arrowreversed{latex}}}},
  sfwd/.style={thick,dashed,postaction={decorate},decoration={markings,mark=at position 0.55 with {\arrow[solid]{latex}}}},
  sbwd/.style={thick,dashed,postaction={decorate},decoration={markings,mark=at position 0.55 with {\arrowreversed[solid]{latex}}}},
  plain/.style={thick}]
\begin{scope}[shift={(0,0)}]
\coordinate (a) at (-1.8,0); \coordinate (b) at (1.8,0); \coordinate (m) at (0,0); \coordinate (t) at (0,1.8);
\draw[plain] (-3.0,0) -- node[below]{$\nu$} (a); \draw[plain] (3.0,0) -- node[below]{$\nu$} (b);
\draw[fwd] (a) -- node[below]{$\chi_{N/2}$} (m); \draw[bwd] (m) -- node[below]{$\chi_{N/2}$} (b);
\node at (m) {\Large$\times$}; \node[above=1pt] at (m) {\small $M_\chi$};
\draw[sbwd] (180:1.8) arc (180:90:1.8); \node at (135:2.3) {$\eta_{N/2}$};
\draw[sfwd] (90:1.8) arc (90:0:1.8); \node at (45:2.3) {$\eta_{N/2}$};
\fill (t) circle (1.5pt);
\draw[thick,dashed] (t) -- ++(-0.45,0.8) node[above]{\small $\langle H\rangle$}; \draw[thick,dashed] (t) -- ++(0.45,0.8) node[above]{\small $\langle H\rangle$};
\node[right] at (0.15,2.05) {\small $\lambda_5$};
\fill (a) circle (1.5pt); \fill (b) circle (1.5pt);
\node[above left] at (a) {\small $y$}; \node[above right] at (b) {\small $y$};
\node[font=\bfseries] at (-2.9,2.4) {(a)};
\node at (0,-1.1) {\small $\mathbb{Z}_2$ mechanism (even $N$)};
\end{scope}
\begin{scope}[shift={(7.5,0)}]
\coordinate (a) at (-1.8,0); \coordinate (b) at (1.8,0); \coordinate (t) at (0,1.8);
\draw[plain] (-3.0,0) -- node[below]{$\nu$} (a); \draw[plain] (3.0,0) -- node[below]{$\nu$} (b);
\draw[fwd] (a) -- node[below]{$\psi_q$} (b);
\draw[sbwd] (180:1.8) arc (180:90:1.8); \node at (135:2.3) {$\eta_{q}$};
\draw[sbwd] (90:1.8) arc (90:0:1.8); \node at (45:2.3) {$\eta_{-q}^{*}$};
\fill (t) circle (1.5pt);
\draw[thick,dashed] (t) -- ++(-0.45,0.8) node[above]{\small $\langle H\rangle$}; \draw[thick,dashed] (t) -- ++(0.45,0.8) node[above]{\small $\langle H\rangle$};
\node[right] at (0.15,2.05) {\small $\lambda$};
\fill (a) circle (1.5pt); \fill (b) circle (1.5pt);
\node[above left] at (a) {\small $y$}; \node[above right] at (b) {\small $y'$};
\node[font=\bfseries] at (-2.9,2.4) {(b)};
\node at (0,-1.1) {\small generalized scotogenic mechanism (any $N$)};
\end{scope}
\end{tikzpicture}}
\caption{The two one-loop mechanisms, shown for topology T3, in which both Higgs fields attach to the scalar line at a single quartic vertex. Arrows indicate the flow of the dark charge. (a) In the $\Z2$ mechanism the loop fields carry charge $N/2\equiv-N/2$, and the flow reverses at the Majorana mass insertion and at the $\lambda_5$ vertex, as in the scotogenic model. (b) In the generalized mechanism the charge $q$ flows unbroken around the loop through a Dirac fermion, the two vertices with external neutrinos have different Yukawa couplings $y$ and $y'$, and the neutrino mass matrix has rank two.}
\label{fig:mechanisms}
\end{figure}
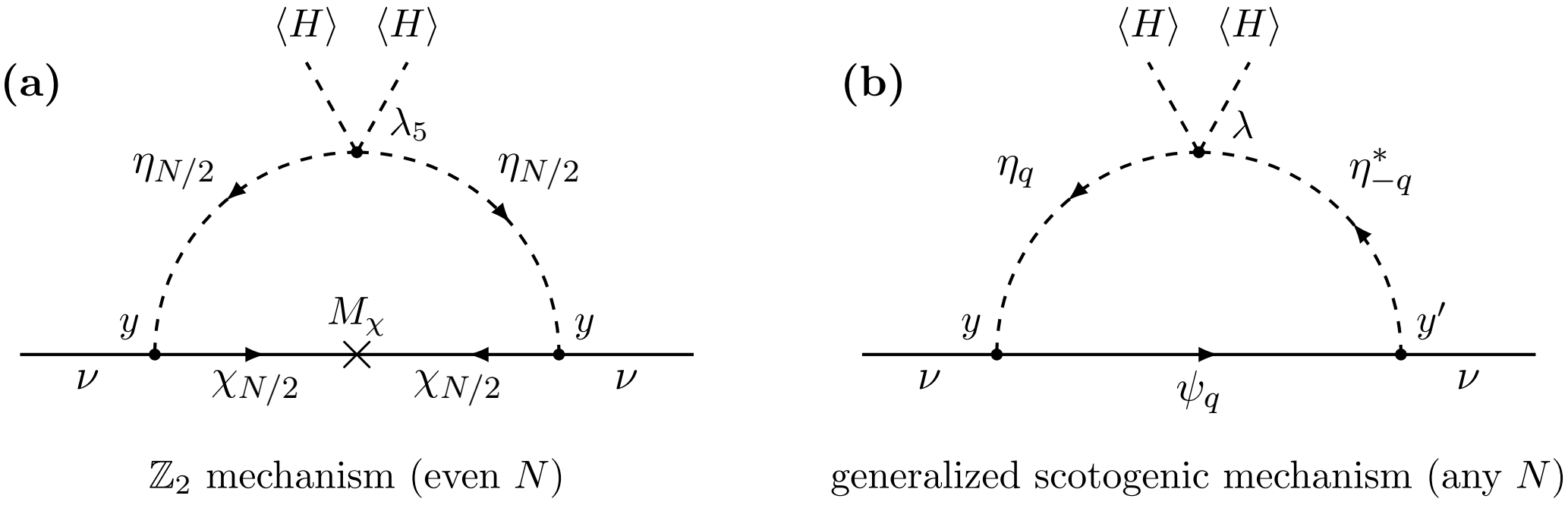

With a $\Z{N}$ dark symmetry all four share a simple property~\cite{Farzan:2012ev}. Since the SM fields are neutral, every vertex on the loop has exactly two dark legs, so the charge of each internal line equals, up to a sign, that of the line before it. Following the charge around the loop one returns either to the same charge or to its opposite. Whatever the topology, this leaves two possibilities:
\begin{itemize}
\item \emph{the $\Z2$ mechanism} (figure~\ref{fig:mechanisms}a): the loop contains fields with $q=N/2$ (an inert doublet $\eta_{N/2}$, a Majorana fermion $\chi_{N/2}$ or a real scalar $s_{N/2}$), for which $\lambda_5$-type couplings and Majorana masses are allowed. The $\Z{N}$ then acts on the loop exactly as a $\Z2$ does. This requires $N$ even. We call such loops $\Z2$-type. Examples are the scotogenic model $\chi\eta$ (T3) and the singlet--doublet fermion model $F\chi s$ (T1-3)~\cite{Ma:2006km,Restrepo:2013aga}. In the scotogenic model, with $\tfrac12\lambda_5(H^\dagger\eta)^2$, $m_\nu=\lambda_5v^2\,y\,y^T F(M_\chi;m_R,m_I)/(32\pi^2M_\chi)$, with the same loop function as in eq.~\eqref{eq:loopF} below and $m_{R,I}$ the masses of the real and imaginary parts of $\eta^0$, $m_R^2-m_I^2=\lambda_5v^2$~\cite{Ma:2006km,Toma:2013zsa};
\item \emph{the generalized scotogenic mechanism}~\cite{Hagedorn:2018spx} (figure~\ref{fig:mechanisms}b): the dark charge flows unbroken around the loop, which therefore contains fields of charge $q$ and $-q$ and Dirac rather than Majorana fermions. In topology T3 this requires two inert doublets $\eta_q,\eta_{-q}$ and a Dirac singlet $\psi_q$, with
\begin{equation}
-\mathcal L\supset y_\alpha\,\bar L_\alpha\tilde\eta_q P_R\psi + y'_\alpha\,\bar L_\alpha\tilde\eta_{-q} P_R\psi^c + \lambda\,(H^\dagger\eta_q)(H^\dagger\eta_{-q})+\text{h.c.}
\label{eq:gsm}
\end{equation}
Lepton number is broken by the product $y\,y'\lambda$. The neutral components of $\eta_q$ and $\eta_{-q}^*$, which carry the same charge, mix through $\lambda$, and the loop gives
\begin{equation}
m_\nu=\frac{\lambda v^2}{32\pi^2M_\psi}\,(y\,y'^T+y'y^T)\,F(M_\psi;m_1,m_2),
\label{eq:mnugen}
\end{equation}
with $v=246$~GeV, $m_{1,2}$ the masses of the two neutral scalar eigenstates, $m_1^2-m_2^2\ge|\lambda|v^2$, and
\begin{equation}
F(M;m_1,m_2)=\frac{M^2}{m_1^2-m_2^2}\left[\frac{m_1^2}{m_1^2-M^2}\ln\frac{m_1^2}{M^2}-\frac{m_2^2}{m_2^2-M^2}\ln\frac{m_2^2}{M^2}\right].
\label{eq:loopF}
\end{equation}
For $m_1\simeq m_2\simeq m_0$, $F\simeq M^2/m_0^2$ for $M\ll m_0$, $F=1/2$ for $M=m_0$, and $F\simeq\ln(M^2/m_0^2)-1$ for $M\gg m_0$. The mass matrix has rank two. With vector-like doublets the same mechanism is realized in topologies T1-2 ($F_q S_q\eta_{-q}\psi_q$) and T1-3 ($F_qF_{-q}S_q\psi_q$). All couplings involved are invariant under a $U(1)$ that extends $\Z{N}$.
\end{itemize}
The loop by itself therefore never needs more than a $\Z2$ or a $U(1)$, irrespective of the topology.

The two mechanisms are not equally available. Real scalars and Majorana fermions can only carry the charge $N/2$, which exists only for even $N$. For odd $N$, therefore, the dark sector contains only complex scalars and Dirac fermions, the $\Z2$ mechanism is impossible, and every model relies on the generalized mechanism; all its dark fermions, including any fermionic DM, are Dirac particles, and with one copy of each field exactly two neutrinos are massive, as discussed below. For even $N$ both mechanisms are possible, and the catalog contains models with either of them, as well as three models with both. For neutrino masses, the line that matters is therefore not between $\Z{N}$ and $\Z2$ but between odd and even $N$: an even-$N$ model with a $\Z2$-type loop is a $\Z2$ scotogenic model completed by additional dark fields, whereas for odd $N$ the neutrino mass mechanism necessarily differs from that of $\Z2$ models.

Neither mechanism breaks lepton number through a coupling that only the $\Z{N}$ allows. In the $\Z2$ mechanism it is broken by a $\lambda_5$-type coupling or a Majorana mass, which a $\Z2$ under which the loop fields are odd also allows, as in the $\Z2$ scotogenic model. In the generalized mechanism it is broken by the product $y\,y'\lambda$, and each of these couplings conserves not only the $\Z{N}$ but also a $U(1)$ that contains it.

This $U(1)$ is defined by giving each field an integer charge $Q_X\equiv q_X\pmod N$, which we call its $U(1)$ charge; for eq.~\eqref{eq:gsm}, $Q(\eta_q)=Q(\psi_q)=q$ and $Q(\eta_{-q})=-q$. The assignment, an \emph{integer lift} of the dark charges, is not unique, since each $Q_X$ can be shifted by a multiple of $N$. A coupling whose $U(1)$ charges add up to zero conserves $Q$; one whose charges add up to a non-zero multiple of $N$, such as $S^3$ for $N=3$, or $S^4$ and $(\eta_{-q}^\dagger\eta_q)^2$ for $N=4$, respects the $\Z{N}$ but not the $U(1)$. We call such couplings \emph{$\Z{N}$-specific}; every model contains some of them, because its symmetry is exactly $\Z{N}$ (section~\ref{sec:framework}). In the 205 models whose neutrino loops are all of the generalized type, including all models with odd $N$, there is a lift under which all couplings that generate neutrino masses conserve $Q$, so that the $\Z{N}$-specific couplings do not enter neutrino masses. In models with a $\Z2$-type loop, by contrast, neutrino masses require $\lambda_5$ or a Majorana mass, whose charges add up to an odd multiple of $N$ for any lift.

The two mechanisms also leave different imprints on the neutrino spectrum. The number of massive neutrinos follows from the lepton portal couplings of the loop fermions. Besides $L$, each of them contains a dark fermion and a dark scalar, one of which must be a doublet, as in $\bar L\tilde\eta\psi$ or $\bar FLS$. Each portal coupling defines a vector $y_\alpha$ in flavor space, and the one-loop mass matrix has the form $m_\nu=\sum_{a\le b}c_{ab}\,(y_ay_b^T+y_by_a^T)$, where the sum runs over the pairs of portal couplings connected by a one-loop diagram. Its rank gives the number $n_\nu$ of massive neutrinos. With one copy of each field:
\begin{itemize}
\item a $\Z2$-type loop with a single Majorana fermion involves one portal coupling, $m_\nu\propto y\,y^T$, and gives $n_\nu=1$. This is the case in 166 models, which are therefore not compatible with oscillation data as they stand and require an additional copy of a loop field, e.g.\ a second $\chi_{N/2}$, as in the $\Z2$ scotogenic model with several singlet fermions. Four further models contain two $\Z2$-type loops sharing the Majorana fermion and have $n_\nu=2$;
\item a generalized loop involves two portal couplings, through $\eta_q$ and $\eta_{-q}$ (or through $F$ and $\eta$, or $F_q$ and $F_{-q}$), so that $m_\nu\propto y\,y'^T+y'y^T$ and $n_\nu=2$. This holds also when several generalized diagrams contribute: in $\Z4$: $F_1S_1\eta_1\eta_3\psi_1$ the T3 and T1-1 diagrams connect the Yukawa vectors $y_1$, $y_3$ of $\eta_1$, $\eta_3$, and the T1-2 diagram connects $y_3$ with the vector $y_F$ of $\bar FLS$, so that $m_\nu\propto y_3v^T+vy_3^T$, a matrix of rank two, with $v$ a combination of $y_1$ and $y_F$. The 205 models in which only this mechanism operates, including all models with odd $N$, therefore give two massive neutrinos and a lightest neutrino that is massless at one loop;
\item when both mechanisms are present, $n_\nu=3$. This happens in three models: $\chi_2\eta_1\eta_2\eta_3\psi_1$ ($\Z4$), $\chi_3\eta_1\eta_3\eta_5\psi_1$ and $\chi_3\eta_2\eta_3\eta_4\psi_2$ ($\Z6$).
\end{itemize}

When the lightest neutrino is massless, oscillation data fix the absolute neutrino masses. With the best-fit oscillation parameters of NuFIT~6.1~\cite{NuFIT61,Esteban:2024eli} (IC24 with SK atmospheric data), which include the first JUNO data, the sum of the neutrino masses is $\sum m_\nu\simeq0.059$~eV for normal ordering and $\simeq0.099$~eV for inverted ordering, and the effective Majorana mass in neutrinoless double beta decay lies, as the single remaining Majorana phase varies, in the range $1.5$--$3.7$~meV and $18$--$48$~meV, respectively. Massless lightest neutrinos are also a feature of other models with a minimal dark sector, see e.g.\ ref.~\cite{Bernal:2018aon}. The DESI DR2 bound from baryon acoustic oscillations and the cosmic microwave background, $\sum m_\nu<0.064$~eV (95\% C.L., $\Lambda$CDM with three degenerate neutrinos)~\cite{Elbers:2025vlz}, lies below the inverted-ordering prediction, and with oscillation constraints included the same data prefer normal ordering~\cite{Elbers:2025vlz}; the normal-ordering prediction lies just below the present limit, within reach of forthcoming cosmological data. The inverted-ordering range of the effective Majorana mass is the target of next-generation neutrinoless double beta decay experiments such as LEGEND-1000~\cite{LEGEND:2021bnm}. These predictions hold for the minimal field content: additional copies of the loop fields increase $n_\nu$. Higher orders can also lift the zero eigenvalue. In 188 of the 205 models with only generalized loops the Lagrangian contains only two lepton portal couplings, so that $m_\nu$ remains in the plane of their two flavor vectors up to negligible effects of the charged-lepton Yukawa couplings~\cite{Davidson:2006tg}. The other 17 have three portal couplings. They too give a massless lightest neutrino at one loop, but in six of them, $\Z3$: $F_1S_1\eta_1\eta_2\psi_1$, $F_1F_2S_1\eta_1\psi_1$, $\Z4$: $F_2\eta_1\eta_3\psi_1s_2$, $\Z5$: $F_1S_1\eta_2\eta_3\psi_2$, $\Z6$: $F_2S_2\eta_1\eta_5\psi_1$ and $\Z8$: $F_2S_2\eta_1\eta_7\psi_1$, dark-sector diagrams starting at two loops give it a mass; in these six the predictions above hold only if this contribution is small. In particular, three massive neutrinos at one loop with odd $N$ require at least three lepton portal couplings connected by one-loop diagrams. This does not happen with up to five multiplets, but does with six, as in $\Z3$: $F_1F_2S_1\eta_1\eta_2\psi_1$.
Besides their loop fields, most models need spectators, because in a model with only loop fields the exact symmetry must be produced by couplings among them. For a $\Z2$-type loop this is impossible for $N>2$, since all loop fields have charge $N/2$ and $\Z{N}$ would not act faithfully: additional fields with other charges are needed. For a generalized loop with charges $\pm q$, the $U(1)$ must be reduced to $\Z{N}$ by a cubic or quartic coupling among fields of charge $\pm q$, such as $(\eta_{-q}^\dagger\eta_q)(\eta_{-q}^\dagger H)$ for $N=3$ or $(\eta_{-q}^\dagger\eta_q)^2$ for $N=4$, which is possible only for $N=3,4$. Hence, apart from the two-mechanism models discussed in section~\ref{sec:byN}, models without spectators exist only for $N=3$ and $N=4$:
\begin{equation}
\Z3:\ \eta_1\eta_2\psi_1,\ F_1S_1\eta_2\psi_1,\ F_1F_2S_1\psi_1;\qquad \Z4:\ \eta_1\eta_3\psi_1,\ F_1S_1\eta_3\psi_1,\ F_1F_3S_1\psi_1,
\end{equation}
together with combinations of them and with a singlet $S_1$ mixing with the doublets, as in $\Z3$: $S_1\eta_1\eta_2\psi_1$ and $\Z4$: $S_1\eta_1\eta_3\psi_1$. These are the $\Z3$ and $\Z4$ versions of the generalized scotogenic model and of its fermionic variants~\cite{Hagedorn:2018spx,deBoer:2023phz}.\footnote{The $\Z3$ models $F_1S_1\eta_2\psi_1$ and $F_1F_2S_1\psi_1$ contain the field content $F_1S_1\psi_1$, which generates neutrino masses at two loops, as in the related $\Z3$ model of ref.~\cite{Ding:2016wbd}; the one-loop contribution dominates.} Apart from the three models with both mechanisms, the $\Z{N}$ is completed by spectators for every $N\ge5$ and in every model with a $\Z2$-type loop.

The unbroken $\Z{N}$ can be the remnant of a $U(1)_D$, possibly gauged, broken by the vacuum expectation value of a scalar $\Phi$ whose $U(1)_D$ charge is $N$, with the dark fields carrying their $U(1)$ charges $Q$~\cite{Krauss:1988zc,Batell:2010bp}; a non-abelian origin is also possible~\cite{Frigerio:2022kyu}. All our models admit such an embedding: with an integer lift of the charges, a coupling whose charges add up to $kN$ arises from a $U(1)_D$-invariant operator with $|k|$ powers of $\Phi$ or $\Phi^*$. $\Z{N}$-specific cubic couplings with $k=1$, such as $S^3$ for $N=3$ or $S\,(\eta_{-q}^\dagger\eta_q)$, come from renormalizable couplings to $\Phi$ and are of order $\langle\Phi\rangle$, and Majorana masses of charge-$N/2$ fermions come from Yukawa couplings $\Phi^*\chi\chi$ for the lift $Q_\chi=N/2$. $\Z{N}$-specific quartic couplings, such as $S^4$, $(\eta_{-q}^\dagger\eta_q)^2$ or $\lambda_5(H^\dagger\eta_{N/2})^2$, Yukawa couplings such as $S\overline{\psi^c}\psi$, and cubic couplings with $k\ge2$ come from operators of dimension five or more and are suppressed by powers of $\langle\Phi\rangle/\Lambda$, with $\Lambda\gg\langle\Phi\rangle$ the scale of new physics.

The consequences are opposite for the two mechanisms. In models whose $\Z2$-type contribution is generated by T3 with the inert doublet $\eta_{N/2}$, the embedding suppresses $\lambda_5$ and with it this contribution, so that it remains small even for sizable Yukawa couplings, as in models where a $\Z4$ is broken to $\Z2$~\cite{Ahriche:2020pwq,delaVega:2024tuu,Kim:2024cwp,Kim:2025zrs,Jobu:2025tto}, but with a larger symmetry surviving at low energies; a coexisting generalized loop still generates neutrino masses without suppression. A real singlet $s_{N/2}$ that mixes with $\eta_{N/2}$ can remove this suppression: the unsuppressed coupling $\mu\,s(\eta^\dagger H)$ generates, through T1-1 diagrams, an effective $\lambda_5\sim\mu^2/m_s^2$, small if $\mu$ is small or $s$ heavy.
In loops without this doublet, such as $F\chi s$, lepton number is broken by the Majorana mass, which is not suppressed. In models with only generalized loops, the couplings that generate neutrino masses are invariant under $U(1)_D$ and unsuppressed, whereas the $\Z{N}$-specific quartic and Yukawa couplings are suppressed, so that the $U(1)$-breaking processes proceed mainly through cubic couplings with $k=1$; semi-annihilations that conserve the $U(1)$, such as $SS\to\psi\nu$ in the $\Z5$ benchmark or $\psi\psi\to Sh$ in the $\Z8$ benchmark, are not suppressed. Because the integer lift is not unique, different lifts correspond to different ultraviolet theories and decide which couplings are suppressed. This embedding is at the level of effective operators; a renormalizable completion of the operators of dimension five or more requires additional heavy fields.

The embedding has further implications. A real scalar of charge $N/2$ must originate from a complex field with $U(1)_D$ charge $N/2$, whose coupling to $\Phi^*$ splits it into two real states; the second is an additional dark particle, which can be much heavier only through a cancellation between the mass of the complex field and the splitting. A Majorana fermion of charge $N/2$ originates from a Weyl fermion with $U(1)_D$ charge $N/2$ and acquires its mass through $\Phi^*\chi\chi$. If $U(1)_D$ is gauged, the vector-like fermions $\psi$ and $F$ do not contribute to anomalies, but charged Weyl fermions that become Majorana do, and additional fermions are needed to cancel them, as in anomaly-free gauged $U(1)$ scotogenic models~\cite{deBoer:2023phz}. If $U(1)_D$ is global, its breaking leaves a Goldstone boson coupled to the dark sector.

\section{Dark matter}
\label{sec:dm}
All 378 models contain, by construction, at least one viable DM candidate. The DM can be a Dirac singlet fermion in 270 of them, a complex singlet scalar in 267, an inert doublet in 237 (with charge $N/2$ and split by a $\lambda_5$-type coupling in 180, and only as part of a mostly-singlet mixture in the other 57), a Majorana singlet in 183, a vector-like doublet in 133 (with charge $N/2$ and split by mixing with a Majorana singlet in 48, and only as part of a mostly-singlet mixture in the other 85), and a real singlet scalar in 75; in 57 models only fermions can be the DM. In every model the DM can be one of the loop fields, so that the couplings that generate neutrino masses also enter its annihilation and detection. In the rest of this section we describe the features of the dark sector that a single $\Z2$ does not allow, and the long-lived particles and freeze-in candidates provided by fields outside the loop.

In the T3 realization of the generalized mechanism, with $\eta_q$, $\eta_{-q}$ and $\psi_q$, the DM can be the loop fermion itself, a Dirac singlet~\cite{Hagedorn:2018spx}. Its annihilation into leptons is then not helicity suppressed, and its relic abundance and lepton flavor violation are controlled by two independent Yukawa couplings, $y$ and $y'$, which also produce rank-two neutrino masses~\cite{Hagedorn:2018spx}. As a Dirac particle, $\psi$ acquires at one loop a magnetic dipole moment and a charge radius from the charged scalars, which lead to direct detection signals~\cite{Hagedorn:2018spx}. If its relic abundance is set by the lepton Yukawa couplings alone, these must be of order one, in tension with lepton flavor violation~\cite{Hagedorn:2018spx,Toma:2013zsa,Vicente:2014wga}; in $\Z{N}$ models, semi-annihilations and conversions through couplings that a $\Z2$ forbids, such as $S\overline{\psi^c}\psi$, can provide the required annihilation with smaller Yukawa couplings. All models with odd $N$ rely on the generalized mechanism, in this form or with vector-like doublets.

Semi-annihilations and conversions are not limited to Dirac DM: all 378 models contain non-Hermitian couplings, which differ from their Hermitian conjugate, among three or four dark fields. Those with three dark fields, present in 336 models, are forbidden by a $\Z2$ and lead to semi-annihilation, $XX\to X^{(*)}+\text{SM}$; examples are $S^3$, $S\psi\psi$, $S^2(\eta^\dagger H)$ or $(\eta_{-q}^\dagger\eta_q)(\eta_{-q}^\dagger H)$. Those with four dark fields, such as $S^4$ or $(\eta_{-q}^\dagger\eta_q)^2$, convert pairs of dark particles into each other. When these couplings involve loop fields, as in $S^2(\eta^\dagger H)$, they connect the DM with the neutrino sector: after electroweak symmetry breaking, $SS\to\chi\nu$ proceeds through an $s$-channel $\eta^0$. Couplings of this kind link the DM abundance to the Yukawa couplings that generate neutrino masses, without a $\Z2$ analog. In the present universe they give rise to monochromatic neutrinos, with $E_\nu=[(m_X+m_{X'})^2-m_f^2]/[2(m_X+m_{X'})]$ for $XX'\to f\nu$, a signal for neutrino telescopes~\cite{Aoki:2014lha,ElAisati:2017ppn,Aoki:2017eqn,IceCube:2023ies}. Such processes, with singlet scalars $X,X'$ annihilating through an $s$-channel loop doublet, are present in 112 models; in each of them, for some viable spectrum, $X$ and $X'$ are both stable and $m_f<m_X+m_{X'}$. Semi-annihilations today can also produce boosted DM particles~\cite{Agashe:2014yua}.

Ref.~\cite{Farzan:2012ev} noted that the subgroups of a discrete symmetry can stabilize several DM particles. In scotogenic models this gives a simple criterion for whether the DM necessarily contains a spectator, whatever the mass spectrum.
It involves the charges $q_1,\ldots,q_r$ of the fields that take part in one-loop neutrino masses, the loop fields and the singlets that mix with them. Let
\begin{equation}
d\equiv\gcd(N,q_1,\ldots,q_r)\,.
\label{eq:spectator_DM}
\end{equation}
If $d>1$, all these charges are multiples of $d$, and since $\Z{N}$ acts faithfully, some spectator carries a charge that is not. The lightest state with such a charge is stable for any mass spectrum: the charges of its decay products could add up to its own only if one of them also carried such a charge, and none of those states is lighter. The DM then always contains a particle that does not take part in neutrino masses, and whose lepton couplings, if any, are not fixed by neutrino masses. This is the case in all 170 models whose neutrino loops are all of the $\Z2$ type, where $d=N/2$, and in 55 of the 205 models with only generalized loops, 36 with $N=6$ and 19 with $N=8$, all with $d=2$. For instance, in the $\Z6$ model $S_1\eta_2\eta_4\psi_2$ the loop fields have even charges, so that $S_1$, the only field with odd charge, is always stable, whereas $\psi_2$ is a second stable particle only if $M_\psi<2m_S$. In total, the DM necessarily contains a spectator in 225 of the 378 models. In the other 153, $d=1$, and for some viable spectra all stable particles take part in neutrino masses.

In all our models, $k_{\max}$ equals the number of charge classes $\{q,-q\}$ that contain a viable candidate: with nearly degenerate masses, no decay among these candidates is open. It is therefore one for $N=3$, up to two for $N=4,5$, up to three for $N=6,7$ and up to four for $N=8$. 
The number of stable DM particles is thus not set by the subgroup structure of $\Z{N}$ alone: kinematics can also close decays that the charges allow. $\Z7$, for instance, has no nontrivial proper subgroup but can stabilize three DM particles. The equality between $k_{\max}$ and the number of charge classes with a viable candidate is not, however, a general property of $\Z{N}$ symmetries. If the dark fermions had no couplings to SM fermions, the Lagrangian would have an accidental dark fermion parity, under which only the dark fermions are odd, and the lightest fermion and the lightest boson with the same charge could both be stable; this is how a $\Z4$ can stabilize three DM particles, a Dirac fermion and a complex scalar with charge 1 and a real scalar with charge 2. In scotogenic models, however, the lepton portal couplings, $\bar L\tilde\eta\psi$, $\bar L\tilde\eta\chi$ or $\bar F L S$, contain exactly one dark fermion and break this parity, so that a dark fermion can decay into a lighter dark boson of the same charge plus a neutrino, and vice versa. For instance, adding the inert doublets $\eta_1,\eta_3$ to the three-component $\Z4$ model gives the one-loop model $S_1\eta_1\eta_3\psi_1s_2$, in which $\psi\to S\nu$ proceeds at tree level through $\bar L\tilde\eta_1\psi$ and the $S$--$\eta_1^0$ mixing, and at most two DM particles are stable.

Which DM particles are stable depends on the mass spectrum: only in 54 models, all with $N=6$, are two of them stable in every mass ordering compatible with viable DM~\cite{Yaguna:2019cvp}. In 35 of these 54 models the two particles are stable for any mass spectrum, and in the other 19 only for spectra with viable DM. In 27 of the 35, the fields of charge 3 and those of charge $\pm2$ interact only through Hermitian portal couplings, so that the $\Z6$ acts as $\Z2\times\Z3$ on two separate sectors, as in $S_2\chi_3\eta_3$ (section~\ref{sec:byN}); in the other 27 models, non-Hermitian couplings link the stable particles.

The breaking of the dark fermion parity can nevertheless be weak, and some dark particles are then long-lived. In twelve models a Dirac singlet $\psi_q$ and a complex singlet $S_q$ with the same charge lie outside the neutrino loop, and $\psi$ has no lepton portal coupling: it couples to the loop fermions only through Yukawa couplings of the form $S'\psi X$, with $S'$ a dark singlet and $X$ a loop fermion. The smallest example is the $\Z4$ model $S_1\chi_2\eta_2\psi_1$, with $S_1\psi_1\chi_2$. When the tree-level decays mediated by these couplings, such as $\psi\to S^*\chi$ for $M_\psi>m_S+M_\chi$ in this example, are kinematically closed, the decays $\psi\to S\nu$ or $S\to\psi\bar\nu$ arise only at one loop and are proportional to these couplings. Setting them to zero makes $\psi$ odd under a parity under which all other fields are even, so that both $\psi$ and $S$ become stable; small values therefore require no fine-tuning~\cite{tHooft:1979rat}, and the heavier of $\psi$ and $S$ is then long-lived. As in the scotogenic model with feebly coupled DM~\cite{Molinaro:2014lfa,Hessler:2016kwm}, such long-lived particles could be produced at colliders, in the decays of heavier dark states or through the Higgs portal of $S$, and decay with a displaced vertex; since $\psi\to S\nu$ is invisible, a visible vertex requires three-body decays such as $\psi\to S\nu h$, $S\nu Z$ or, through the charged scalar in the loop, $S\ell^\pm W^{\mp(*)}$; for very small couplings they could also decay in the early universe or today, producing monochromatic neutrinos. The same happens in two models, $F_1\eta_2\eta_3\eta_4\psi_2$ ($\Z5$) and $F_2\eta_1\eta_4\eta_5\psi_1$ ($\Z6$), for a vector-like doublet $F$ and an inert doublet $\eta$ with the same charge. In all other models, the coupling between a dark fermion, a dark boson with the same charge and a lepton arises at tree level.

DM may also be a feebly interacting massive particle (FIMP), produced by freeze-in through couplings to the thermal bath so small that it never reaches equilibrium~\cite{Hall:2009bx}. This is plausible for a field with a single coupling, because such a coupling can be made tiny without fine-tuning: setting it to zero enlarges the symmetry~\cite{tHooft:1979rat}. Scalars always have portal couplings to the Higgs and to every other scalar, and doublets have gauge interactions, so the natural FIMP candidates are the singlet fermions. In our catalog, 173 fermion DM candidates, in 158 models, have a single Yukawa coupling, i.e.\ a single field monomial, possibly with two chiral coefficients. Most of them (120) are the Majorana fermion of a $\Z2$-type loop, whose only coupling is $\bar L\tilde\eta\chi$ or $\bar FH\chi$, as in the FIMP realization of the scotogenic model~\cite{Molinaro:2014lfa,Hessler:2016kwm}; neutrino masses must then come from additional copies of the loop fields or from another neutrino loop.

The other 53, in 52 models, are spectator fermions whose single coupling is either a Yukawa coupling to other dark fields, such as $S\psi\chi$, $s\overline{\psi^c}\psi$, $S^*\overline{\psi^c}\psi$ or $\bar FH\chi$, or a lepton portal $\bar L\tilde\eta\psi$ that by itself does not violate lepton number. For these, freeze-in proceeds through decays such as $s\to\psi\psi$ or $\eta\to\psi\nu$ and has nothing to do with neutrino masses. Examples already appear with four fields. In the $\Z4$ models $\chi_2\eta_2\psi_1s_2$ and $F_2\chi_2\psi_1s_2$, $\psi$ couples only through $s\overline{\psi^c}\psi$, so that $\psi_1$ and $s_2$ form the minimal model of fermion FIMP DM of ref.~\cite{Yaguna:2023kyu}, here embedded in a scotogenic model. In the first, $s$ is not needed for the minimal T3 diagram; its mixing with $\eta_2^0$ adds T1-1 contributions and, together with its Higgs portal, keeps $s$ in equilibrium, so that $\psi$ is produced in $s\to\psi\psi$ decays; in the second, $s$ is itself a loop field. The same happens with a complex singlet in $S_2\chi_4\eta_4\psi_1$ ($\Z8$), where $\psi$ couples only through $S_2^*\overline{\psi^c}\psi$ and is produced in $S_2\to\psi\psi$ decays. In $S_1\chi_2\eta_2\psi_1$ a tiny $S\psi\chi$ makes $\psi$ a FIMP and, at the same time, the heavier of $\psi$ and $S$ long-lived. Finally, in the $\Z4$ model $\chi_2\eta_1\eta_2\psi_1$, $\psi$ couples only through $\bar L\tilde\eta_1\psi$, as in the FIMP scotogenic model but with a Dirac fermion.

\section{Overview of the models}
\label{sec:overview}
Table~\ref{tab:counts} gives the number of viable models for each $N$ and number of fields. There are 378 of them; 77 further models are excluded because, for every mass ordering, one of their stable states is a doublet without a mass splitting (appendix~\ref{app:excluded}), and five because of a decoupled Majorana fermion (section~\ref{sec:framework}). In 257 models only topology T3 contributes, in 43 only T1-3 and in 23 only T1-2. In the remaining 55 several topologies contribute: in 47 the topologies are T3 and T1-1, from a singlet scalar that mixes with the doublets of a T3 loop; of the eight models with vector-like doublets, two combine T1-2 and T1-3, two T3, T1-1 and T1-2, and four all four topologies. T1-1 therefore always occurs together with T3. The neutrino mass mechanism is of the $\Z2$ type in 170 models, of the generalized type in 205, and both are present in three.

\begin{table}[t]
\centering
\begin{tabular}{cccccccc}
\toprule
$N$ & 3 fields & 4 fields & 5 fields & total & $k_{\max}\ge2$ & $k_{\max}\ge3$ & generalized \\
\midrule
3 & 1 & 4 & 3 & 8 & 0 & 0 & 8 \\
4 & 2 & 17 & 50 & 69 & 56 & 0 & 31 \\
5 & -- & 2 & 19 & 21 & 13 & 0 & 21 \\
6 & 1 & 18 & 136 & 155 & 146 & 29 & 69 \\
7 & -- & 1 & 23 & 24 & 13 & 2 & 24 \\
8 & -- & 7 & 94 & 101 & 89 & 41 & 52 \\
\midrule
total & 4 & 49 & 325 & 378 & 317 & 72 & 205 \\
\bottomrule
\end{tabular}
\caption{Number of viable one-loop models for each $N$ and number of new multiplets. The last three columns give the number of models that can stabilize at least two or three DM particles, and the number of models in which neutrino masses are generated only by the generalized mechanism (section~\ref{sec:numass}).}
\label{tab:counts}
\end{table}

\begin{table}[t]
\centering
\begin{tabular}{ccccccc}
\toprule
 & \multicolumn{4}{c}{$k_{\max}$} & \\
\cmidrule(lr){2-5}
$n_\nu$ & 1 & 2 & 3 & 4 & total \\
\midrule
1 &  0 & 111 & 52 & 3 & 166 \\
2 & 61 & 131 & 17 & 0 & 209 \\
3 &  0 &   3 &  0 & 0 &   3 \\
\midrule
total & 61 & 245 & 69 & 3 & 378 \\
\bottomrule
\end{tabular}
\caption{Number of models for each number $n_\nu$ of massive neutrinos and maximal number $k_{\max}$ of stable DM particles, with one copy of each field. $k_{\max}$ counts the particles that can be stable for a common mass spectrum, irrespective of their relic abundances.}
\label{tab:rank-multiplicity}
\end{table}

The number of models does not grow with $N$. For odd $N$ the $\Z2$ mechanism is not available, and comparatively few models exist. For even $N$ the main restriction is the requirement that the symmetry be exactly $\Z{N}$: the dark $U(1)$ must be reduced to $\Z{N}$ by a renormalizable coupling whose total $U(1)$ charge is a non-zero multiple of $N$, which becomes harder as $N$ grows. $\Z6\simeq\Z2\times\Z3$ is particularly easy to realize, since the $\Z2$ factor arises from any charge-3 field that is real, Majorana or has a $\lambda_5$-type coupling, and the $\Z3$ factor from cubic couplings such as $S_2^3$, whereas for $\Z8$ a coupling with charge 8, such as $S_2^4$ or $S_2S_3^2$, is needed. As a result, of the field contents with three to five multiplets on which $\Z{N}$ acts faithfully and that allow the Weinberg operator, an accidental $U(1)$ eliminates 325 of 739 (44\%) for $N=6$ but 580 of 863 (67\%) for $N=8$.

The neutrino sector also limits the number of DM particles (table~\ref{tab:rank-multiplicity}): with one copy of each multiplet, every model in our catalog has $n_\nu+k_{\max}\le5$, with equality in 23. Models that account for both observed mass splittings, $n_\nu\ge2$, can therefore stabilize at most three DM particles, and those with $n_\nu=3$ at most two. Of the 212 models with $n_\nu\ge2$, 17 allow three stable DM particles, all with $n_\nu=2$. In our catalog, therefore, three DM particles and a realistic neutrino spectrum with one copy of each multiplet imply a lightest neutrino that is massless at one loop.

The extreme cases show why. The three models with $k_{\max}=4$ are $\Z8$ models in which the $\Z2$-type loop $\chi_4\eta_4$ generates neutrino masses and three spectators occupy the charge classes $\{\pm1\}$, $\{\pm2\}$ and $\{\pm3\}$ (section~\ref{sec:byN}). Each of the four charge classes can provide a stable particle, but the loop contains a single lepton portal coupling, so that $m_\nu\propto y\,y^T$ and $n_\nu=1$. A second copy of $\chi_4$ gives $n_\nu=2$ without changing $k_{\max}$, since it adds no new charge class. Conversely, the three models with $n_\nu=3$ use all five multiplets in two loops: the $\Z2$-type loop occupies the charge class $N/2$, and the Dirac fermion and the two doublets of the generalized loop a single class $\{q,-q\}$. The two loops provide three independent lepton portal couplings, but only two charge classes are populated, so that $k_{\max}=2$.

Table~\ref{tab:features} collects the characteristic features of sections~\ref{sec:numass} and~\ref{sec:dm}, each with an example with as few fields as possible.

\begin{table}[t]
\centering
\small
\begin{tabular}{@{}>{\raggedright\arraybackslash}p{4.6cm}>{\raggedright\arraybackslash}p{4.7cm}>{\raggedright\arraybackslash}p{4.8cm}@{}}
\toprule
feature & simplest model & key couplings / processes \\
\midrule
Dirac DM in the loop, $n_\nu=2$ & $\Z3$: $\eta_1\eta_2\psi_1$; $\Z4$: $\eta_1\eta_3\psi_1$ & $(H^\dagger\eta_q)(H^\dagger\eta_{-q})$ \\
generalized mechanism with vector-like doublets & $\Z3$: $F_1S_1\eta_2\psi_1$ (T1-2), $F_1F_2S_1\psi_1$ (T1-3) & $\bar F_1LS$, $\bar F_2LS^*$, $\psi$--$F$ mixing \\
semi-annihilating scalar DM & $\Z6$: $S_2\chi_3\eta_3$; $\Z3$: $S_1\eta_1\eta_2\psi_1$ & $S_2^3$; $S_1^3$, $S_1^2(H^\dagger\eta_1)$ \\
DM necessarily contains a particle outside the loop & $\Z4$: $S_1\chi_2\eta_2$; $\Z6$: $S_2\chi_3\eta_3$ & $\Z4$: $S_1^2(\eta_2^\dagger H)$, $SS\to\chi\nu$; $\Z6$: $S_2^3$ \\
two components, one Yukawa-coupled to the loop & $\Z4$: $\eta_1\eta_3\psi_1s_2$; $\Z8$: $S_2\eta_1\eta_7\psi_1$ & $s\overline{\psi^c}\psi$; $S_2^*\overline{\psi^c}\psi$ \\
three components & $\Z6$: $S_1S_2\chi_3\eta_3$; $\Z8$: $S_1S_2\chi_4\eta_4$ & $\Z6$: $S_1^2S_2^*$, $S_1S_2(\eta_3^\dagger H)$; $\Z8$: $S_1^2S_2^*$, $S_2^2(\eta_4^\dagger H)$ \\
four components & $\Z8$: $S_1S_2S_3\chi_4\eta_4$ & -- \\
$n_\nu=3$ from two mechanisms & $\Z4$: $\chi_2\eta_1\eta_2\eta_3\psi_1$; $\Z6$: $\chi_3\eta_2\eta_3\eta_4\psi_2$ & $\Z2$-type and generalized loops \\
long-lived dark particle & $\Z4$: $S_1\chi_2\eta_2\psi_1$ & $S_1\psi_1\chi_2$: $\psi\to S\nu$ at one loop \\
natural FIMP (spectator fermion with one coupling) & $\Z4$: $\chi_2\eta_2\psi_1s_2$, $S_1\chi_2\eta_2\psi_1$ & $s\overline{\psi^c}\psi$~\cite{Yaguna:2023kyu}; $S\psi\chi$ \\
\bottomrule
\end{tabular}
\caption{Characteristic features of one-loop $\Z{N}$ scotogenic models, with the simplest model displaying each of them. The features in the last two rows also occur in $\Z2$ models~\cite{Molinaro:2014lfa,Hessler:2016kwm}, but here they arise from fields outside the neutrino loop.}
\label{tab:features}
\end{table}

\section{Benchmark models}
\label{sec:bench}
Before surveying all models, we describe in detail eight of them, at least one for each value of $N$, that illustrate the main features of sections~\ref{sec:numass} and~\ref{sec:dm}. To our knowledge, none of them has been studied before.\footnote{Models in which a $\Z4$ is spontaneously broken to $\Z2$ and the inert doublet mixes with a complex singlet~\cite{Ahriche:2020pwq,Kim:2024cwp,Kim:2025zrs} share part of the field content of the $\Z4$ model $S_1\chi_2\eta_2$ (section~\ref{sec:benchA}), but have a different symmetry and neutrino mass mechanism.} For each of them we give all non-Hermitian renormalizable couplings of the new fields; the Hermitian terms, including mass terms and portal quartic couplings such as $|X|^2|Y|^2$ and $|H^\dagger\eta|^2$, are always present and not written. We use the notation of eq.~\eqref{eq:gsm}: $\tilde\eta=i\sigma_2\eta^*$, $\psi$ is a Dirac fermion with both chiralities carrying the same charge, $\chi$ is a right-handed Weyl fermion written in four-component notation, with Majorana mass term $\tfrac12M_\chi\overline{\chi^c}\chi+\text{h.c.}$, and $M$ denotes the typical mass of the new particles. Neutrino masses are written in terms of the loop function $F$ of eq.~\eqref{eq:loopF}, evaluated at the masses of the relevant loop fermion and neutral scalars.

\subsection{\texorpdfstring{$\Z3$: $S_1\eta_1\eta_2\psi_1$}{Z3: S1 eta1 eta2 psi1}}
\label{sec:benchZ3}
This model adds semi-annihilations, including one with a neutrino in the final state, to the simplest $\Z3$ scotogenic model. The $\Z3$ version of the generalized scotogenic model, $\eta_1\eta_2\psi_1$ with $\eta_2\equiv\eta_{-1}$, is completed by a complex singlet of charge 1. The non-Hermitian couplings are
\begin{align}
-\mathcal L\supset{}& M_\psi\bar\psi\psi+\big[y_\alpha\,\bar L_\alpha\tilde\eta_1P_R\psi+y'_\alpha\,\bar L_\alpha\tilde\eta_2P_R\psi^c+\tfrac12\,S\,\overline{\psi^c}(y_LP_L+y_RP_R)\psi+\lambda\,(H^\dagger\eta_1)(H^\dagger\eta_2)\nonumber\\
&+\mu_1\,S(\eta_1^\dagger H)+\mu_2\,S^*(\eta_2^\dagger H)+\frac{\mu_3}{3}S^3+\mu'\,S\,(\eta_2^\dagger\eta_1)+\kappa_1\,S^2(\eta_2^\dagger H)+\kappa_2\,S^{*2}(\eta_1^\dagger H)\nonumber\\
&+\lambda_1(\eta_2^\dagger\eta_1)(\eta_2^\dagger H)+\lambda_2(\eta_1^\dagger\eta_2)(\eta_1^\dagger H)+\lambda_3\,S^2(\eta_1^\dagger\eta_2)+\text{h.c.}\big].
\label{eq:benchZ3}
\end{align}
Neutrino masses have the structure of eq.~\eqref{eq:mnugen}, with two massive neutrinos. The mixing terms $\mu_{1,2}$ also mix $S$ with $\eta_1^0$ and $\eta_2^{0*}$, so that three neutral scalars run in the loop and contributions with topology T1-1 appear (section~\ref{sec:numass}), but $m_\nu$ remains proportional to $y\,y'^T+y'y^T$; eq.~\eqref{eq:mnugen} holds in the limit $\mu_{1,2}\to0$. Since all fields carry charge $\pm1$, there is a single DM particle: the Dirac fermion $\psi$ or a scalar that, through $\mu_{1,2}$, is a mixture of $S$, $\eta_1^0$ and $\eta_2^{0*}$ and must be mostly singlet. The couplings $\mu_3$, $\mu'$, $\kappa_{1,2}$, $\lambda_{1,2}$ and $y_{L,R}$ break the $U(1)$ under which $(S,\eta_1,\eta_2,\psi)$ carry charges $(1,1,-1,1)$ to $\Z3$. For scalar DM they lead to the characteristic semi-annihilations $SS\to S^*h$~\cite{Belanger:2012zr} (the scalars $S$ and $\eta_1$, both with charge 1, form the $\Z3$ scalar model of ref.~\cite{Belanger:2012vp}), and, through $\kappa_2$, to $S^*S^*\to\psi\nu$, a semi-annihilation into a monochromatic neutrino; for fermion DM, $y_{L,R}$ induce $\psi\psi\to S^*h$. Semi-annihilations of Dirac and scalar $\Z3$ DM were studied in the two-loop model of refs.~\cite{Ma:2007gq,Aoki:2014cja}; here they coexist with one-loop, rank-two neutrino masses. The cubic couplings $\mu_3$ and $\mu'$ carry three units of charge and, in the ultraviolet picture of section~\ref{sec:numass}, are not suppressed, whereas the quartic couplings $\kappa_{1,2}$, $\lambda_{1,2}$ and the Yukawa couplings $y_{L,R}$ arise from operators of dimension five.

\subsection{\texorpdfstring{$\Z3$: $F_1F_2S_1\psi_1$}{Z3: F1 F2 S1 psi1}}
\label{sec:benchZ3F}
This model realizes the generalized mechanism with vector-like doublets, through topology T1-3, and ties the doublet admixture of fermion DM to neutrino masses. Its field content is that of the gauged $U(1)$ model T1-3-A of ref.~\cite{deBoer:2023phz}, here with an unbroken $\Z3$ and $F_2\equiv F_{-1}$. The non-Hermitian couplings are
\begin{align}
-\mathcal L\supset{}& M_\psi\bar\psi\psi+M_{F_1}\bar F_1F_1+M_{F_2}\bar F_2F_2+\big[y_\alpha\,\bar F_1L_\alpha S+y'_\alpha\,\bar F_2L_\alpha S^*\nonumber\\
&+\bar\psi(h_LP_L+h_RP_R)\tilde H^\dagger F_1+\overline{\psi^c}(h'_LP_L+h'_RP_R)\tilde H^\dagger F_2\nonumber\\
&+\tfrac12\,S\,\overline{\psi^c}(y_LP_L+y_RP_R)\psi+S\,\bar F_2(z_LP_L+z_RP_R)F_1+\frac{\mu_3}{3}S^3+\text{h.c.}\big].
\label{eq:benchZ3F}
\end{align}
With $Q(F_1,F_2,S,\psi)=(1,-1,1,1)$, the $\Z3$-specific couplings are $\mu_3$, $y_{L,R}$ and $z_{L,R}$; in the ultraviolet picture of section~\ref{sec:numass}, $\mu_3$ is not suppressed, whereas the Yukawa couplings arise from operators of dimension five. The couplings $h_{L,R}$ and $h'_{L,R}$ mix the three neutral Dirac fermions of charge 1, $F_1^0$, $(F_2^0)^c$ and $\psi$, whose mass term is $\bar\Psi_L\mathcal M\Psi_R+\text{h.c.}$, with $\Psi=(F_1^0,(F_2^0)^c,\psi)$ and $\mathcal M=\mathcal U\,\mathrm{diag}(M_i)\,\mathcal V^\dagger$; $\mathcal M$ has no $F_1^0$--$(F_2^0)^c$ entry, since such a term would carry hypercharge. The loop with $S$ then gives
\begin{equation}
m_\nu=\frac{1}{16\pi^2}\,(y\,y'^T+y'y^T)\sum_{i=1}^3\mathcal V_{1i}\,\mathcal U^*_{2i}\,M_i\,\frac{M_i^2}{M_i^2-m_S^2}\ln\frac{M_i^2}{m_S^2},
\end{equation}
where the indices 1 and 2 refer to $F_1^0$ and $(F_2^0)^c$; the missing entry makes the divergent parts cancel, and $m_\nu$ is proportional to $hh'v^2$. Two neutrinos are massive, and since the model has only two lepton portal couplings, the lightest one remains massless beyond one loop up to negligible effects of the charged-lepton Yukawa couplings (section~\ref{sec:numass}): the two-loop contributions of the subsets $F_1S_1\psi_1$ and $F_2S_1\psi_1$, proportional to $y\,y^T$ and $y'y'^T$, lie in the same plane, so that the rank remains two. All fields carry charge $\pm1$, so there is a single DM particle: $S$ or the lightest Dirac fermion, which must be mostly $\psi$. Its doublet admixture, of order $hv/M_F$, gives it a $Z$ coupling, to which $F_1^0$ and $(F_2^0)^c$, with opposite weak isospin, contribute with opposite signs. The couplings that set this admixture also generate neutrino masses: direct detection bounds $h$ and $h'$ unless their contributions cancel, and at fixed $m_\nu$ this pushes $y$ and $y'$ up, toward the limits from lepton flavor violation. For scalar DM, $\mu_3$ induces the semi-annihilation $SS\to S^*h$~\cite{Belanger:2012zr}; for fermion DM, $y_{L,R}$ induce $\psi\psi\to S^*h$. The heavier of $S$ and the fermion decays at tree level, e.g.\ $\psi\to S\nu$ through the lepton portals and the mixing.

\subsection{\texorpdfstring{$\Z4$: $S_1\chi_2\eta_2$}{Z4: S1 chi2 eta2}}
\label{sec:benchA}
This is one of the two smallest models in which the DM always contains a particle outside the neutrino loop; unlike the other, $\Z6$: $S_2\chi_3\eta_3$, here the spectator couples to the loop fields through a non-Hermitian coupling, $S^2(\eta^\dagger H)$. The scotogenic model with $\chi$ and $\eta$ of charge $2$ ($\to-1$) is completed by a complex singlet $S$ of charge 1 ($\to i$). The non-Hermitian couplings are
\begin{equation}
-\mathcal L\supset y_\alpha\,\bar L_\alpha\tilde\eta\,\chi+\tfrac12M_\chi\overline{\chi^c}\chi+\frac{\lambda_5}{2}(H^\dagger\eta)^2+\kappa_1\,S^2(\eta^\dagger H)+\kappa_2\,S^{*2}(\eta^\dagger H)+\frac{\lambda_S}{4}S^4+\text{h.c.}.
\label{eq:benchA}
\end{equation}
Neutrino masses arise as in the scotogenic model (section~\ref{sec:numass}), with one massive neutrino per copy of $\chi$; a realistic spectrum requires at least two copies, which does not affect the $\Z4$ structure. Since $S$ is the only field with odd charge, it is stable for any spectrum, whereas the lightest of $\chi$, $\eta_R^0$ and $\eta_I^0$ is a second stable particle if it is lighter than $2m_S$. The DM therefore always contains a particle that does not take part in neutrino masses and has no lepton Yukawa coupling. The couplings $\kappa_{1,2}$, which have no $\Z2$ analog, connect the two sectors: after electroweak symmetry breaking they induce $SS\to\chi\nu$ (and its conjugate) through an $s$-channel $\eta^0$, a semi-annihilation into a monochromatic neutrino, as well as $SS\to\eta h$ and, for $M_\chi>2m_S$, the decay $\chi\to SS\nu$. The coupling $\lambda_S$ induces the conversion $SS\leftrightarrow S^*S^*$. The scalar sector of this model, $\eta_2$ and $S_1$, is the semi-annihilating $\Z4$ scalar model of refs.~\cite{Belanger:2012vp,Belanger:2014bga}; the Majorana fermion $\chi$ turns it into a scotogenic model and links the two DM particles to neutrino masses. Adding a Dirac singlet $\psi_1$, with $S\psi\chi$, gives the model $S_1\chi_2\eta_2\psi_1$, in which, if $\psi\to S^*\chi$ is kinematically closed, $\psi\to S\nu$ arises only at one loop (section~\ref{sec:dm}); since $S\psi\chi$ is the only coupling of $\psi$, it can naturally be tiny, making $\psi$ a FIMP and the heavier of $\psi$ and $S$ long-lived.

\subsection{\texorpdfstring{$\Z4$: $\eta_1\eta_3\psi_1s_2$}{Z4: eta1 eta3 psi1 s2}}
\label{sec:benchC}
The $\Z4$ model with a Dirac fermion $\psi$ of charge 1 and a real scalar $s$ of charge 2 is a minimal two-component DM model~\cite{Yaguna:2021rds}. Adding the inert doublets $\eta_1$ and $\eta_3\equiv\eta_{-1}$ turns it into a model of neutrino masses:
\begin{align}
-\mathcal L\supset{}& M_\psi\bar\psi\psi+\big[y_\alpha\,\bar L_\alpha\tilde\eta_1P_R\psi+y'_\alpha\,\bar L_\alpha\tilde\eta_3P_R\psi^c+\tfrac12\,s\,\overline{\psi^c}(y_LP_L+y_RP_R)\psi\nonumber\\
&+\lambda\,(H^\dagger\eta_1)(H^\dagger\eta_3)+\mu'\,s\,(\eta_3^\dagger\eta_1)+\frac{\lambda_6}{2}(\eta_3^\dagger\eta_1)^2+\text{h.c.}\big].
\label{eq:benchC}
\end{align}
Neutrino masses are given by eq.~\eqref{eq:mnugen}, with two massive neutrinos. The DM consists of $\psi$, which must be the lightest state with odd charge for the model to be viable and is then always stable, and of $s$ if $m_s<2M_\psi$. The interactions of the original two-component model, $s\overline{\psi^c}\psi$ and the Higgs portal of $s$, are now complemented by the lepton Yukawa couplings of $\psi$, which open the annihilation channels $\psi\bar\psi\to\ell\bar\ell,\nu\bar\nu$ through $t$-channel doublets, and by the trilinear coupling $\mu'$, which connects $s$ to the neutrino sector. In this model the couplings $y,y'$ that set neutrino masses also contribute to the relic abundance of the fermionic component, whereas the scalar component can be probed through its Higgs portal.

\subsection{\texorpdfstring{$\Z5$: $S_1\eta_2\eta_3\psi_2$}{Z5: S1 eta2 eta3 psi2}}
\label{sec:benchB}
This model illustrates the odd-$N$ predictions with the fewest fields possible for $\Z5$: it is one of the two $\Z5$ models with four fields. The generalized loop $\eta_2\eta_3\psi_2$ (with $\eta_3\equiv\eta_{-2}$) is completed by a singlet of charge 1:
\begin{align}
-\mathcal L\supset{}& M_\psi\bar\psi\psi+\big[y_\alpha\,\bar L_\alpha\tilde\eta_2P_R\psi+y'_\alpha\,\bar L_\alpha\tilde\eta_3P_R\psi^c+\tfrac12\,S\,\overline{\psi^c}(y_L P_L+y_RP_R)\psi\nonumber\\
&+\lambda\,(H^\dagger\eta_2)(H^\dagger\eta_3)+\mu'\,S\,(\eta_3^\dagger\eta_2)+\kappa_1\,S^2(\eta_2^\dagger H)+\kappa_2\,S^{*2}(\eta_3^\dagger H)+\text{h.c.}\big]
\label{eq:benchB}
\end{align}
Neutrino masses are given by eq.~\eqref{eq:mnugen}, so that two neutrinos are massive and the lightest one is massless, with the predictions of section~\ref{sec:numass}. With the charges $Q(\eta_2)=Q(\psi)=2$, $Q(\eta_3)=-2$ and $Q(S)=1$, the $\Z5$-specific couplings are $\mu'$ and $y_{L,R}$, which carry five units. The neutral components of $\eta_{2,3}$ are complex and are not viable DM candidates in the sense of section~\ref{sec:framework}, so the DM consists of the Dirac fermion $\psi$, of $S$, or of both. Since $\psi$ (charge 2) can decay into $SS\nu$ and $S$ (charge 1) into $\bar\psi\bar\psi$, both are stable if $M_\psi<2m_S$ and $m_S<2M_\psi$. The Yukawa couplings $y_{L,R}$ induce conversions $\psi\bar\psi\leftrightarrow SS^*$ and semi-annihilations such as $\psi\psi\to S^*h$, and $\kappa_1$ gives $SS\to\psi\nu$ through an $s$-channel $\eta_2^0$. The relic abundance of $\psi$ is set by its annihilation into leptons through $y,y'$, which also determine neutrino masses and lepton flavor violation~\cite{Hagedorn:2018spx}, and by the $\Z5$-specific couplings to $S$.

\subsection{\texorpdfstring{$\Z6$: $\chi_3\eta_2\eta_3\eta_4\psi_2$}{Z6: chi3 eta2 eta3 eta4 psi2}}
\label{sec:benchD}
This five-field model contains a $\Z2$-type loop, $\chi_3\eta_3$, and a generalized loop, $\eta_2\eta_4\psi_2$ with $\eta_4\equiv\eta_{-2}$:
\begin{align}
-\mathcal L\supset{}& M_\psi\bar\psi\psi+\big[y^\chi_\alpha\,\bar L_\alpha\tilde\eta_3\chi+\tfrac12M_\chi\overline{\chi^c}\chi+y_\alpha\,\bar L_\alpha\tilde\eta_2P_R\psi+y'_\alpha\,\bar L_\alpha\tilde\eta_4P_R\psi^c\nonumber\\
&+\frac{\lambda_5}{2}(H^\dagger\eta_3)^2+\lambda\,(H^\dagger\eta_2)(H^\dagger\eta_4)\nonumber\\
&+\lambda_a\,(\eta_4^\dagger\eta_2)(\eta_4^\dagger H)+\lambda_b\,(\eta_2^\dagger\eta_4)(\eta_2^\dagger H)+\lambda_c\,(\eta_3^\dagger\eta_2)(\eta_3^\dagger\eta_4)+\text{h.c.}\big].
\label{eq:benchD}
\end{align}
The neutrino mass matrix is the sum of the two contributions,
\begin{equation}
m_\nu=\frac{\lambda_5v^2}{32\pi^2M_\chi}\,y^\chi y^{\chi T}F(M_\chi;m_{3R},m_{3I})+\frac{\lambda v^2}{32\pi^2M_\psi}\,(y\,y'^T+y'y^T)F(M_\psi;m_1,m_2),
\end{equation}
of rank one and two respectively, so that all three neutrinos are massive with one copy of each field, and the lightest neutrino mass is not predicted. On the DM side, the lightest state with charge 3 (the lightest of $\chi$, $\eta^0_{3R}$, $\eta^0_{3I}$, split by $\lambda_5$) and the lightest state with charge $\pm2$, which must be $\psi$ for a viable model, are both stable for any mass spectrum, since neither charge can be built from the other. Each of the two DM particles thus belongs to its own neutrino mass loop, and each annihilates into leptons through the Yukawa couplings that generate one part of $m_\nu$. The two sectors are connected by the non-Hermitian coupling $\lambda_c$, which converts pairs of charge-3 doublets into pairs of charge-$\pm2$ doublets, whereas $\lambda_a$ and $\lambda_b$, with three dark fields, induce semi-annihilations within the charge-$\pm2$ sector. A single $\Z6$ can thus combine the two one-loop mechanisms, give three massive neutrinos and two-component DM, with each component tied to neutrino masses.

\subsection{\texorpdfstring{$\Z7$: $S_1S_2\eta_3\eta_4\psi_3$}{Z7: S1 S2 eta3 eta4 psi3}}
\label{sec:benchZ7}
This model can stabilize three DM particles, one of which takes part in neutrino masses. The generalized loop $\eta_3\eta_4\psi_3$, with $\eta_4\equiv\eta_{-3}$, is completed by two complex singlets of charges 1 and 2:
\begin{align}
-\mathcal L\supset{}& M_\psi\bar\psi\psi+\big[y_\alpha\,\bar L_\alpha\tilde\eta_3P_R\psi+y'_\alpha\,\bar L_\alpha\tilde\eta_4P_R\psi^c+\tfrac12\,S_1\overline{\psi^c}(y_LP_L+y_RP_R)\psi+\lambda\,(H^\dagger\eta_3)(H^\dagger\eta_4)\nonumber\\
&+\kappa_1\,S_1S_2(\eta_3^\dagger H)+\kappa_2\,S_1^*S_2^*(\eta_4^\dagger H)+\kappa_3\,S_2^2(\eta_4^\dagger H)+\kappa_4\,S_2^{*2}(\eta_3^\dagger H)+\mu'\,S_1(\eta_4^\dagger\eta_3)\nonumber\\
&+\mu_{12}\,S_1^2S_2^*+\lambda_{12}\,S_1S_2^3+\lambda'\,S_1S_2^*(\eta_3^\dagger\eta_4)+\text{h.c.}\big].
\label{eq:benchZ7}
\end{align}
Neutrino masses are given by eq.~\eqref{eq:mnugen}, with two massive neutrinos. The DM can consist of up to three particles, $S_1$, $S_2$ and $\psi$, one in each of the three charge classes $\pm1$, $\pm2$ and $\pm3$; all three are stable, with the doublets heavier, if $m_{S_2}<2m_{S_1}$, $m_{S_1}<2M_\psi$, $M_\psi<2m_{S_2}$, $M_\psi<m_{S_1}+m_{S_2}$, $m_{S_1}<M_\psi+m_{S_2}$ and $m_{S_2}<m_{S_1}+M_\psi$; the neutral components of $\eta_{3,4}$ are complex and are not viable DM candidates in the sense of section~\ref{sec:framework}. This is a fermionic counterpart of the three-component scalar $\Z7$ model~\cite{Belanger:2022esk}, in which one component, $\psi$, generates neutrino masses. The singlets are connected to the neutrino sector through $\kappa_{1\ldots4}$, which induce semi-annihilations with a neutrino in the final state, such as $S_1S_2\to\psi\nu$ and $S_2S_2\to\bar\psi\nu$, through $\mu'$ and $\lambda'$, and, for $S_1$, through the Yukawa couplings $y_{L,R}$; among themselves they interact through $\mu_{12}$ and $\lambda_{12}$, as in the scalar model.

\subsection{\texorpdfstring{$\Z8$: $S_2\eta_1\eta_7\psi_1$}{Z8: S2 eta1 eta7 psi1}}
\label{sec:benchZ8}
In this model the $\Z8$ enters through a single coupling, and the DM can consist of the loop fermion and a singlet coupled to it. The generalized loop $\eta_1\eta_7\psi_1$, with $\eta_7\equiv\eta_{-1}$, is completed by a complex singlet of charge 2:
\begin{align}
-\mathcal L\supset{}& M_\psi\bar\psi\psi+\big[y_\alpha\,\bar L_\alpha\tilde\eta_1P_R\psi+y'_\alpha\,\bar L_\alpha\tilde\eta_7P_R\psi^c+\tfrac12\,S^*\overline{\psi^c}(y_LP_L+y_RP_R)\psi\nonumber\\
&+\lambda\,(H^\dagger\eta_1)(H^\dagger\eta_7)+\mu'\,S^*(\eta_7^\dagger\eta_1)+\frac{\lambda_S}{4}S^4+\text{h.c.}\big]
\label{eq:benchZ8}
\end{align}
With charges $(S,\eta_1,\eta_7,\psi)=(2,1,-1,1)$, every coupling is invariant under a $U(1)$ except $\lambda_S$, so that the neutrino mass mechanism and all interactions between the two DM particles conserve the $U(1)$; in the ultraviolet picture, $\lambda_S$ arises from an operator of dimension five. The DM consists of $\psi$, which must be the lightest state with odd charge for the model to be viable and is then always stable, and of $S$ if $m_S<2M_\psi$; otherwise $S\to\psi\psi$. Neutrino masses are given by eq.~\eqref{eq:mnugen}. The two DM particles interact through the Yukawa couplings $y_{L,R}$, which induce the conversion $\psi\bar\psi\leftrightarrow SS^*$ and the semi-annihilation $\psi\psi\to S h$, and $S$ couples to the neutrino sector through $\mu'$.

\section{Models for each \texorpdfstring{$N$}{N}}
\label{sec:byN}
We now survey the models for each value of $N$, ordered by the number of fields. Models with three and four fields are described individually, except for the benchmarks of section~\ref{sec:bench}, to which we refer; for five fields we only point out what is new. The models with three and four fields are listed in appendix~\ref{app:cat34}, with their loop fields and topology, the number of massive neutrinos, the DM candidates and all non-Hermitian couplings with three or four dark fields; those with five fields are listed in compact form in appendix~\ref{app:cat5}.

\subsection{\texorpdfstring{$\Z3$}{Z3}}
All fields carry charge $\pm1$, so there is a single DM particle in every model, and all models have $n_\nu=2$.

\emph{Three fields.} The only model is the generalized scotogenic model $\eta_1\eta_2\psi_1$ (T3), studied with two copies of $\psi$ in ref.~\cite{Okada:2020oxh} and with one in ref.~\cite{Herms:2023cyy}, in which the $U(1)$ is reduced to $\Z3$ by $(\eta_2^\dagger\eta_1)(\eta_2^\dagger H)$ and $(\eta_1^\dagger\eta_2)(\eta_1^\dagger H)$. The doublets are complex and not split, so the DM is the Dirac fermion $\psi$; the $\Z3$ couplings involve only the heavier scalars.

\emph{Four fields.} Adding a singlet gives the benchmark $S_1\eta_1\eta_2\psi_1$ (section~\ref{sec:benchZ3}). Adding a vector-like doublet instead, $F_1\eta_1\eta_2\psi_1$, gives a Yukawa coupling $F\psi\eta_1$ and a fermionic DM that can be singlet--doublet mixed. The other two models, $F_1S_1\eta_2\psi_1$ (T1-2) and $F_1F_2S_1\psi_1$ (T1-3, the benchmark of section~\ref{sec:benchZ3F}), realize the generalized mechanism with vector-like doublets; in both $S^3$ and $S\psi\psi$ are present, and in the first $S^2(\eta_2^\dagger H)$ gives $SS\to\bar\psi\nu$.

\emph{Five fields.} The three models combine the previous ones, two of them with two neutrino loops, and bring no new features.

\subsection{\texorpdfstring{$\Z4$}{Z4}}
There are two charge classes, $\pm1$ and $2$. Since the lepton portal breaks the dark fermion parity (section~\ref{sec:dm}), up to two DM particles can be stable. Both mechanisms are possible: $\Z2$-type loops use fields of charge 2 ($\chi_2\eta_2$ or $F_2\chi_2s_2$) and give $n_\nu=1$, generalized loops use fields of charge $\pm1$ and give $n_\nu=2$.

\emph{Three fields.} The generalized model $\eta_1\eta_3\psi_1$, with $(\eta_3^\dagger\eta_1)^2$ as the only $\Z4$-specific coupling, has a single Dirac DM. The other model, $S_1\chi_2\eta_2$, is the benchmark of section~\ref{sec:benchA}, the smallest $\Z4$ model in which the DM necessarily includes a particle outside the neutrino loop.

\emph{Four fields.} The 17 models fall into three groups.
(i) Generalized loop $\eta_1\eta_3\psi_1$ plus a fourth field: with $S_1$, $F_1$ or $F_2$ the DM can be a singlet-like scalar or fermion mixed with the loop fields, or $\psi$ itself, and remains single-component; with $\eta_2$ or $s_2$ a second DM particle is possible. The model with $s_2$ is the benchmark of section~\ref{sec:benchC}.
(ii) The vector-like generalized loops $F_1S_1\eta_3\psi_1$ (T1-2) and $F_1F_3S_1\psi_1$ (T1-3), whose $U(1)$ is reduced to $\Z4$ by $S^4$.
(iii) $\Z2$-type loops, $\chi_2\eta_2$ or $F_2\chi_2s_2$, completed by an odd spectator: $S_1$ (with $S_1^2(\eta_2^\dagger H)$ or $S_1^2s_2$), $\eta_1$ (with $(\eta_1^\dagger)^2\eta_2H$), $\psi_1$ (with $s\psi\psi$, $S\psi\chi$ or $F\psi\eta$), or $F_1$. In all of them the lightest odd state is always stable, and those containing $S_1$ and $\eta_2$ have the semi-annihilation $SS\to\chi\nu$ of the benchmark. Several of them contain natural FIMP candidates (section~\ref{sec:dm}).

\emph{Five fields.} Most models combine the structures above, with two exceptions. The model $\chi_2\eta_1\eta_2\eta_3\psi_1$ contains both a $\Z2$-type loop ($\chi_2\eta_2$) and a generalized one ($\eta_1\eta_3\psi_1$), and gives three massive neutrinos; the two sectors are linked by $(\eta_2^\dagger\eta_1)(\eta_2^\dagger\eta_3)$ and $(\eta_1^\dagger\eta_2^\dagger\eta_3H)$-type couplings, and the DM can consist of $\psi$ and $\chi$ or $\eta_2^0$. Two models, $F_2S_1\chi_2\eta_2s_2$ and $F_2\chi_2\eta_2\psi_1s_2$, contain two $\Z2$-type loops sharing $\chi$, giving $n_\nu=2$.

\subsection{\texorpdfstring{$\Z5$}{Z5}}
Since $N$ is odd only the generalized mechanism exists, and all 21 models have $n_\nu=2$. The charges $\pm1$ and $\pm2$ allow up to two DM particles. Minimal models need four fields: a generalized loop and a spectator that breaks its $U(1)$. With the spectator of charge 1, the loop fields carry charges $\pm2$.

\emph{Four fields.} In $\eta_1\eta_2\eta_3\psi_2$ the $U(1)$ is broken by $\eta_1(\eta_2^\dagger)^2\eta_3$ and $(\eta_1^\dagger)^2\eta_2H$, and the DM is $\psi_2$. The other model, $S_1\eta_2\eta_3\psi_2$, is the benchmark of section~\ref{sec:benchB}. 

\emph{Five fields.} New loops appear: the generalized loop with charges $\pm1$ ($\eta_1\eta_4\psi_1$), which needs two additional fields, and its vector-like versions $F_1S_1\eta_4\psi_1$ and $F_1F_4S_1\psi_1$. The maximal number of DM particles remains two.

\subsection{\texorpdfstring{$\Z6$}{Z6}}
$\Z6\simeq\Z2\times\Z3$ has three charge classes, $\pm1$, $\pm2$ and $3$. $\Z2$-type loops use charge 3 ($\chi_3\eta_3$, $F_3\chi_3s_3$); generalized loops use charges $\pm1$ or $\pm2$.

\emph{Three fields.} The single model, $S_2\chi_3\eta_3$, is the scotogenic model together with a $\Z3$-charged singlet. The DM can consist of $S$ and the lightest of $\chi,\eta^0$; the two sectors are connected only by Hermitian portal couplings, so the model is a $\Z2$ and a $\Z3$ model side by side, and $S$ semi-annihilates through $S^3$~\cite{Belanger:2012zr}.

\emph{Four fields.} The 18 models are of two kinds. Twelve have the $\Z2$-type loop $\chi_3\eta_3$ (or $F_3\chi_3s_3$) and additional fields. When the spectators carry only the charges 2 and 3 (e.g.\ $S_2$ together with $\eta_2$, $s_3$, $F_2$ or $F_3$), the charge-3 and charge-$\pm2$ sectors are connected only by Hermitian portal couplings, as in $S_2\chi_3\eta_3$; a charge-1 spectator connects them more strongly, e.g.\ through $S_1^2(\eta_2^\dagger H)$ or $S_1^2\eta_1\eta_3^\dagger$. Two models, $S_1S_2\chi_3\eta_3$ and $S_2\chi_3\eta_3\psi_1$, can have three DM particles; in the first, $S_1S_2(\eta_3^\dagger H)$ gives $S_1S_2\to\chi\nu$, a semi-annihilation of two different DM particles into a neutrino. The other six have a generalized loop, $\eta_1\eta_5\psi_1$ or $\eta_2\eta_4\psi_2$; in $S_1\eta_2\eta_4\psi_2$, $S^2(\eta_2^\dagger H)$ gives $SS\to\psi\nu$. In $\eta_2\eta_3\eta_4\psi_2$ the DM can consist of the Dirac fermion $\psi_2$ from the neutrino loop and the inert doublet $\eta_3$, split by $\lambda_5(H^\dagger\eta_3)^2$ and converted into loop scalars through $(\eta_3^\dagger\eta_2)(\eta_3^\dagger\eta_4)$.

\emph{Five fields.} Two new structures appear. First, models in which a $\Z2$-type loop and a generalized loop coexist: $\chi_3\eta_1\eta_3\eta_5\psi_1$ and $\chi_3\eta_2\eta_3\eta_4\psi_2$, both with three massive neutrinos; the second is the benchmark of section~\ref{sec:benchD}. Second, many more models with three DM particles (27) appear.

\subsection{\texorpdfstring{$\Z7$}{Z7}}
All models have $n_\nu=2$, and up to three DM particles are possible.

\emph{Four fields.} The only model, $\eta_1\eta_2\eta_5\psi_2$, has a generalized loop with charges $\pm2$, its $U(1)$ broken by $\eta_1\eta_2(\eta_5^\dagger)^2$ and $(\eta_1^\dagger)^2\eta_2H$, and a single Dirac DM.

\emph{Five fields.} Multi-component DM requires five fields for $\Z7$: 11 models allow two DM particles, and two allow three: $S_1S_2\eta_3\eta_4\psi_3$, the benchmark of section~\ref{sec:benchZ7}, and $S_1\eta_2\eta_5\psi_2\psi_3$, in which the DM can consist of two Dirac fermions and a scalar and the $U(1)$ is broken only by $S_1\overline{\psi_3^c}\psi_3$.

\subsection{\texorpdfstring{$\Z8$}{Z8}}
The four charge classes, $\pm1$, $\pm2$, $\pm3$ and $4$, allow up to four DM particles. Both mechanisms are possible.

\emph{Four fields.} The seven models are: $\eta_1\eta_3\eta_5\psi_3$, with a single Dirac DM; $S_2\eta_1\eta_7\psi_1$, the benchmark of section~\ref{sec:benchZ8}; $S_1\eta_2\eta_6\psi_2$, a generalized loop with a singlet that can be a second DM particle, coupled to the loop scalars through $S_1^2(\eta_2^\dagger H)$; and four models with the $\Z2$-type loop $\chi_4\eta_4$ completed by singlets, $\eta_2$ or $\psi_1$: $S_1\chi_4\eta_2\eta_4$ (two DM particles) and $S_1S_2\chi_4\eta_4$, $S_1S_3\chi_4\eta_4$ and $S_2\chi_4\eta_4\psi_1$ (three). The last three, together with $S_1\eta_2\eta_6\psi_2$, contain a coupling of the type $S_iS_j(\eta^\dagger H)$ with a loop doublet, giving semi-annihilations into a neutrino, e.g.\ $S_2S_2\to\chi\nu$.

\emph{Five fields.} Four DM particles become possible in three models, $S_1S_2S_3\chi_4\eta_4$, $S_1S_2\chi_4\eta_4\psi_3$ and $S_2\chi_4\eta_4\psi_1\psi_3$, all with the scotogenic loop $\chi_4\eta_4$ and spectator singlets, and therefore with $n_\nu=1$ (table~\ref{tab:rank-multiplicity}). The $\Z2$-type loop $F_4\chi_4s_4$ also appears.

\section{Conclusions}
\label{sec:conclusions}
Scotogenic models connect neutrino masses and dark matter through a single symmetry, which is almost always a $\Z2$. To find out what changes when this symmetry is an unbroken $\Z{N}$, we have classified one-loop scotogenic models with $3\le N\le8$ and up to five new $SU(2)$ singlets and doublets, and found 378 field contents with viable dark matter, 212 of which give at least two massive neutrinos with one copy of each field. On the neutrino side, a $\Z{N}$ allows, besides the $\Z2$ mechanism, the generalized scotogenic mechanism, in which the dark charge flows unbroken around a loop with Dirac fermions; whatever the topology, these are the only two possibilities. For odd $N$ the generalized mechanism is the only one. All odd-$N$ models, and the even-$N$ models with only generalized loops, then predict, with one copy of each field, a lightest neutrino that is massless at one loop, so that oscillation data fix the absolute neutrino masses (section~\ref{sec:numass}). With five fields the two mechanisms can coexist under one $\Z4$ or $\Z6$, giving three massive neutrinos. Apart from some models with $N=3$ and 4 and the three models with both mechanisms, the $\Z{N}$ is completed by spectator fields that do not take part in neutrino masses, and in 225 of the 378 models the DM necessarily contains one of them, whatever the mass spectrum.

These spectators, together with the loop fields, give the dark sector several features that a single $\Z2$ does not allow: Dirac DM with rank-two neutrino masses, semi-annihilation couplings that tie the DM to the neutrino sector and can produce neutrino lines, DM that necessarily contains a particle outside the loop, and up to four DM components. They also provide long-lived dark particles and natural FIMP candidates outside the neutrino loop.

The benchmarks of section~\ref{sec:bench} and the catalog in appendices~\ref{app:cat34} and~\ref{app:cat5} identify, for each of these features, the simplest models that realize it. Their phenomenology, from relic abundances with semi-annihilations and conversions to neutrino lines and lepton flavor violation, remains to be explored.

\section*{Acknowledgments}
During this work we used AI tools for literature searches, for writing and running the code used in the classification and its cross-checks, and for drafting and revising the manuscript. The authors take full responsibility for the content of this work.

O.Z. has been partially supported by Sostenibilidad-UdeA, the UdeA/CODI Grants 2022-52380, 2024-76476 and 2024-76711. 
\appendix
\section{Method}
\label{app:method}
\paragraph{Invariants and symmetry.} For each $N$ and each content with up to five multiplets we enumerate all renormalizable monomials and keep those that are gauge and $\Z{N}$ invariant. $SU(2)$ invariance is decided by computing the invariant subspace of the tensor product explicitly, projected onto tensors symmetric under exchange of identical bosons (and of identical Weyl fermions). The exponent vectors of the invariants span an integer lattice $\Lambda$; the full phase symmetry of the Lagrangian is obtained from the Smith normal form of $\mathbb Z^n/\Lambda$, and we require it to be exactly $\Z{N}$ on the new fields. The Weinberg operator is allowed by the symmetry if and only if the exponent vector of $(LH)^2$ lies in $\Lambda$; whether it is generated, and at which order, is decided by the diagrams described below. For $\eta_1\eta_3\psi_1$ with $N=4$, for instance, the couplings $(H^\dagger\eta_1)(H^\dagger\eta_3)$, $\bar L\tilde\eta_1\psi$ and $\bar L\tilde\eta_3\psi^c$ fix the phases of the new fields to $\alpha_3=-\alpha_1$ and $\alpha_\psi=\alpha_1$, up to a rotation of the leptons, and $(\eta_3^\dagger\eta_1)^2$ imposes $4\alpha_1=0$: the symmetry is $\Z4$. The Weinberg operator is allowed because the product $y\,y'\lambda$ breaks lepton number by two units.

\paragraph{Loop order.} Treating each invariant as a vertex with multiplicity $n_v$, and the Higgs legs as external (vacuum expectation values or external Higgs fields), a connected diagram with external legs $L,L$ has $\ell=\sum_v n_v(d_v-2)/2$ loops, where $d_v$ counts the non-Higgs legs of vertex $v$. For singlets and doublets, a vertex with two dark fields and a pair $HH^\dagger$ is allowed only if a mass or mixing term between the same two fields is, since $\mathbf2\otimes\mathbf2$ contains a singlet; additional Higgs pairs therefore never lower the order at which the dimension-five operator $(LH)^2$ arises. The vertices are the invariants of the Lagrangian with their Lorentz structure, so that Majorana mass insertions occur only for fields of charge $N/2$. A Higgs propagator inside the diagram adds one loop and never lowers the loop order. We obtain the minimal order from an integer program over the $n_v$, with the external leptons required to sit on vertices involving new fields. A solution may describe a disconnected diagram, but each component without external legs contains at least one loop and adds $\ell_c-1\ge0$, so the component attached to the two leptons has at most the same order. The result has been verified at the level of $SU(2)$ components for the minimal models.

\paragraph{Neutrino rank, stability and $U(1)$ charges.} Each lepton portal coupling provides a flavor vector $y_a$, and $m_\nu\propto\sum c_{ab}(y_ay_b^T+y_by_a^T)$ over the pairs of portals connected by a one-loop diagram; its generic rank gives $n_\nu$. For a given spectrum we go through the lightest states of the fields in order of increasing mass. A state is stable unless its charge, or the opposite one, can be formed by lighter states, any number of them, whose masses add up to less than its own; this includes all two- and multi-body thresholds, such as $m_2<2m_1$. Requirement 1 guarantees that every decay allowed by the charges has a non-vanishing amplitude at some order, because a vanishing amplitude would require an additional symmetry. We scan random and hierarchical spectra, including every mass ordering with nearly degenerate masses; the results do not change when the number of spectra is increased from a few hundred to about $10^4$ per model. For example, in $\Z8$: $S_1S_2S_3\chi_4\eta_4$, the masses $1:1.2:1.4:1.6:2$ make $S_1$, $S_2$, $S_3$ and $\chi$ stable. For each model with only generalized loops we search for an integer lift $Q_X\equiv q_X\bmod N$ of the charges under which all one-loop contributions to $m_\nu$ conserve $Q$; such a lift exists in all 205 models.

\paragraph{Checks.} Running the same code for $N=2$ with our field set gives two minimal one-loop models, $\chi\eta$ (T3) and $F\chi s$ (T1-3), and five viable models with up to five multiplets, all of which contain one of them. This agrees with the one-loop $\Z2$ classification of ref.~\cite{Restrepo:2013aga} restricted to singlets and doublets with neutral components: the models T3-B and T1-3-A of that reference coincide with $\chi\eta$ and $F\chi s$, while T1-1-A ($\chi\eta s$) and T1-2-A ($F\chi\eta s$) contain them. For $N=3$ and $N=4$ we recover the generalized scotogenic model and its vector-like variants~\cite{Hagedorn:2018spx,deBoer:2023phz}. Equivalent charge assignments, related by $q\to aq$ with $a$ coprime to $N$ (which includes $q\to-q$), are identified, so that each model appears only once.

\paragraph{Interactive catalog.} All viable models, with their neutrino loops, $n_\nu$, $k_{\max}$, DM candidates and non-Hermitian couplings, and the field contents excluded in section~\ref{sec:framework} and appendix~\ref{app:excluded}, are contained in the interactive HTML file attached to this article, which runs in a web browser without network access.

\clearpage
\section{Models with three and four fields}
\label{app:cat34}
Table~\ref{tab:cat34} lists the 53 viable models with three and four fields. For each model we give the neutrino loop(s), with their topology and mechanism (U: generalized; $\Z2$: $\Z2$-type; \mbox{T3+T1-1} when a singlet outside the minimal T3 subset mixes with the loop doublets and adds T1-1 contributions), the number $n_\nu$ of massive neutrinos with one copy of each field, the fields whose lightest state can be a viable DM candidate (a doublet with $q\neq N/2$ only as part of a mostly-singlet mixture), and $k_{\max}$, the maximal number of simultaneously stable DM particles. The last two columns list all non-Hermitian couplings with three and four dark fields, written as field monomials, with $SU(2)$ contractions, chiralities and Lorentz structure implicit; e.g.\ $S_1^2\eta_2^\dagger H$ stands for $S_1^2(\eta_2^\dagger H)$ and $S_1\psi_1^2$ for $S_1\overline{\psi_1^c}\psi_1$ and $S_1\overline{\psi_1}\psi_1^c$. Hermitian couplings, mass terms, mixings with two dark fields and lepton portal couplings are not listed. For models with only generalized loops, a minimal set of couplings that break the $U(1)$ is shown in boldface (the choice is not always unique).

\begingroup\footnotesize\setlength{\tabcolsep}{3pt}\renewcommand{\arraystretch}{1.15}\setlength{\LTcapwidth}{\textwidth}
\begin{longtable}{@{}>{\raggedright\arraybackslash}p{2.0cm}>{\raggedright\arraybackslash}p{3.3cm}c>{\raggedright\arraybackslash}p{1.6cm}c>{\raggedright\arraybackslash}p{3.3cm}>{\raggedright\arraybackslash}p{2.5cm}@{}}
\caption{Viable one-loop models with three and four fields. For each model we give the neutrino loop(s) with topology and mechanism, $n_\nu$, the fields that can provide a viable DM candidate, $k_{\max}$, and all non-Hermitian couplings with three and four dark fields; for models with only generalized loops a minimal set of couplings breaking the $U(1)$ is shown in boldface.}\label{tab:cat34}\\
\toprule
&&&&& \multicolumn{2}{c}{non-Hermitian couplings} \\
\cmidrule(l){6-7}
fields & $\nu$ loop(s) & $n_\nu$ & DM & $k_{\max}$ & with 3 dark fields & with 4 dark fields \\
\midrule
\endfirsthead
\multicolumn{7}{@{}l}{\small\emph{Table~\ref{tab:cat34} (continued)}}\\[2pt]
\toprule
&&&&& \multicolumn{2}{c}{non-Hermitian couplings} \\
\cmidrule(l){6-7}
fields & $\nu$ loop(s) & $n_\nu$ & DM & $k_{\max}$ & with 3 dark fields & with 4 dark fields \\
\midrule
\endhead
\bottomrule
\endfoot
\multicolumn{7}{@{}l}{$\mathbb{Z}_3$, three fields}\\*[1pt]
$\eta_{1}\,\eta_{2}\,\psi_{1}$ & $\eta_{1}\,\eta_{2}\,\psi_{1}$\ (T3,\,U) & 2 & $\psi_{1}$ & 1 & $\boldsymbol{(\eta_{1}^{\dagger})^2\eta_{2}H}$, $\boldsymbol{\eta_{1}(\eta_{2}^{\dagger})^2H}$ & -- \\*
\midrule
\multicolumn{7}{@{}l}{$\mathbb{Z}_3$, four fields}\\*[1pt]
$F_{1}\,F_{2}\,S_{1}\,\psi_{1}$ & $F_{1}\,F_{2}\,S_{1}\,\psi_{1}$\ (T1-3,\,U) & 2 & $F_{1}\,F_{2}\,S_{1}\,\psi_{1}$ & 1 & $\boldsymbol{S_{1}F_{1}\bar{F}_{2}}$, $\boldsymbol{S_{1}\psi_{1}^2}$, $\boldsymbol{S_{1}^3}$ & -- \\
$F_{1}\,S_{1}\,\eta_{2}\,\psi_{1}$ & $F_{1}\,S_{1}\,\eta_{2}\,\psi_{1}$\ (T1-2,\,U) & 2 & $F_{1}\,S_{1}\,\eta_{2}\,\psi_{1}$ & 1 & $\boldsymbol{S_{1}\psi_{1}^2}$, $\boldsymbol{S_{1}^2\eta_{2}^{\dagger}H}$, $\boldsymbol{S_{1}^3}$ & -- \\
$F_{1}\,\eta_{1}\,\eta_{2}\,\psi_{1}$ & $\eta_{1}\,\eta_{2}\,\psi_{1}$\ (T3,\,U) & 2 & $F_{1}\,\psi_{1}$ & 1 & $\boldsymbol{(\eta_{1}^{\dagger})^2\eta_{2}H}$, $\boldsymbol{\eta_{1}(\eta_{2}^{\dagger})^2H}$, $\boldsymbol{\psi_{1}F_{1}\eta_{1}}$ & -- \\
$S_{1}\,\eta_{1}\,\eta_{2}\,\psi_{1}$ & $\eta_{1}\,\eta_{2}\,\psi_{1}$\ (T3+T1-1,\,U) & 2 & $S_{1}\,\eta_{1}\,\eta_{2}\,\psi_{1}$ & 1 & $\boldsymbol{(S_{1}^*)^2\eta_{1}^{\dagger}H}$, $\boldsymbol{(\eta_{1}^{\dagger})^2\eta_{2}H}$, $\boldsymbol{S_{1}\eta_{1}\eta_{2}^{\dagger}}$, $\boldsymbol{S_{1}\psi_{1}^2}$, $\boldsymbol{S_{1}^2\eta_{2}^{\dagger}H}$, $\boldsymbol{S_{1}^3}$, $\boldsymbol{\eta_{1}(\eta_{2}^{\dagger})^2H}$ & $S_{1}^2\eta_{1}^{\dagger}\eta_{2}$ \\*
\midrule
\multicolumn{7}{@{}l}{$\mathbb{Z}_4$, three fields}\\*[1pt]
$S_{1}\,\chi_{2}\,\eta_{2}$ & $\chi_{2}\,\eta_{2}$\ (T3,\,$\mathbb{Z}_2$) & 1 & $S_{1}\,\chi_{2}\,\eta_{2}$ & 2 & $(S_{1}^*)^2\eta_{2}^{\dagger}H$, $S_{1}^2\eta_{2}^{\dagger}H$ & $S_{1}^4$ \\
$\eta_{1}\,\eta_{3}\,\psi_{1}$ & $\eta_{1}\,\eta_{3}\,\psi_{1}$\ (T3,\,U) & 2 & $\psi_{1}$ & 1 & -- & $\boldsymbol{\eta_{1}^2(\eta_{3}^{\dagger})^2}$ \\*
\midrule
\multicolumn{7}{@{}l}{$\mathbb{Z}_4$, four fields}\\*[1pt]
$F_{1}\,F_{3}\,S_{1}\,\psi_{1}$ & $F_{1}\,F_{3}\,S_{1}\,\psi_{1}$\ (T1-3,\,U) & 2 & $F_{1}\,F_{3}\,S_{1}\,\psi_{1}$ & 1 & -- & $\boldsymbol{S_{1}^4}$ \\
$F_{1}\,S_{1}\,\chi_{2}\,\eta_{2}$ & $\chi_{2}\,\eta_{2}$\ (T3,\,$\mathbb{Z}_2$) & 1 & $S_{1}\,\chi_{2}\,\eta_{2}$ & 2 & $(S_{1}^*)^2\eta_{2}^{\dagger}H$, $S_{1}^2\eta_{2}^{\dagger}H$ & $S_{1}^4$ \\
$F_{1}\,S_{1}\,\eta_{3}\,\psi_{1}$ & $F_{1}\,S_{1}\,\eta_{3}\,\psi_{1}$\ (T1-2,\,U) & 2 & $F_{1}\,S_{1}\,\eta_{3}\,\psi_{1}$ & 1 & -- & $\boldsymbol{S_{1}^4}$ \\
$F_{1}\,\chi_{2}\,\eta_{2}\,\psi_{1}$ & $\chi_{2}\,\eta_{2}$\ (T3,\,$\mathbb{Z}_2$) & 1 & $F_{1}\,\chi_{2}\,\eta_{2}\,\psi_{1}$ & 2 & $\psi_{1}F_{1}\eta_{2}$ & -- \\
$F_{1}\,\eta_{1}\,\eta_{3}\,\psi_{1}$ & $\eta_{1}\,\eta_{3}\,\psi_{1}$\ (T3,\,U) & 2 & $F_{1}\,\psi_{1}$ & 1 & -- & $\boldsymbol{\eta_{1}^2(\eta_{3}^{\dagger})^2}$ \\
$F_{2}\,S_{1}\,\chi_{2}\,\eta_{2}$ & $\chi_{2}\,\eta_{2}$\ (T3,\,$\mathbb{Z}_2$) & 1 & $F_{2}\,S_{1}\,\chi_{2}\,\eta_{2}$ & 2 & $(S_{1}^*)^2\eta_{2}^{\dagger}H$, $S_{1}^2\eta_{2}^{\dagger}H$ & $S_{1}^4$ \\
$F_{2}\,S_{1}\,\chi_{2}\,s_{2}$ & $F_{2}\,\chi_{2}\,s_{2}$\ (T1-3,\,$\mathbb{Z}_2$) & 1 & $F_{2}\,S_{1}\,\chi_{2}\,s_{2}$ & 2 & $S_{1}^2s_{2}$ & $S_{1}^4$ \\
$F_{2}\,\chi_{2}\,\psi_{1}\,s_{2}$ & $F_{2}\,\chi_{2}\,s_{2}$\ (T1-3,\,$\mathbb{Z}_2$) & 1 & $F_{2}\,\chi_{2}\,\psi_{1}\,s_{2}$ & 2 & $s_{2}\psi_{1}^2$ & -- \\
$F_{2}\,\eta_{1}\,\eta_{3}\,\psi_{1}$ & $\eta_{1}\,\eta_{3}\,\psi_{1}$\ (T3,\,U) & 2 & $\psi_{1}$ & 1 & $\bar{\psi}_{1}F_{2}\eta_{3}$, $\boldsymbol{\psi_{1}F_{2}\eta_{1}}$ & $\boldsymbol{\eta_{1}^2(\eta_{3}^{\dagger})^2}$ \\
$S_{1}\,\chi_{2}\,\eta_{1}\,\eta_{2}$ & $\chi_{2}\,\eta_{2}$\ (T3,\,$\mathbb{Z}_2$) & 1 & $S_{1}\,\chi_{2}\,\eta_{1}\,\eta_{2}$ & 2 & $(S_{1}^*)^2\eta_{2}^{\dagger}H$, $(\eta_{1}^{\dagger})^2\eta_{2}H$, $S_{1}\eta_{1}\eta_{2}^{\dagger}$, $S_{1}^2\eta_{2}^{\dagger}H$ & $S_{1}^4$ \\
$S_{1}\,\chi_{2}\,\eta_{2}\,\psi_{1}$ & $\chi_{2}\,\eta_{2}$\ (T3,\,$\mathbb{Z}_2$) & 1 & $S_{1}\,\chi_{2}\,\eta_{2}\,\psi_{1}$ & 2 & $(S_{1}^*)^2\eta_{2}^{\dagger}H$, $S_{1}\psi_{1}\chi_{2}$, $S_{1}^2\eta_{2}^{\dagger}H$ & $S_{1}^4$ \\
$S_{1}\,\chi_{2}\,\eta_{2}\,s_{2}$ & $\chi_{2}\,\eta_{2}$\ (T3+T1-1,\,$\mathbb{Z}_2$) & 1 & $S_{1}\,\chi_{2}\,\eta_{2}\,s_{2}$ & 2 & $(S_{1}^*)^2\eta_{2}^{\dagger}H$, $S_{1}^2\eta_{2}^{\dagger}H$, $S_{1}^2s_{2}$ & $S_{1}^4$ \\
$S_{1}\,\eta_{1}\,\eta_{3}\,\psi_{1}$ & $\eta_{1}\,\eta_{3}\,\psi_{1}$\ (T3+T1-1,\,U) & 2 & $S_{1}\,\eta_{1}\,\eta_{3}\,\psi_{1}$ & 1 & -- & $S_{1}^2\eta_{1}^{\dagger}\eta_{3}$, $\boldsymbol{S_{1}^2\eta_{1}\eta_{3}^{\dagger}}$, $\boldsymbol{S_{1}^4}$, $\boldsymbol{\eta_{1}^2(\eta_{3}^{\dagger})^2}$ \\
$\chi_{2}\,\eta_{1}\,\eta_{2}\,\psi_{1}$ & $\chi_{2}\,\eta_{2}$\ (T3,\,$\mathbb{Z}_2$) & 1 & $\chi_{2}\,\eta_{2}\,\psi_{1}$ & 2 & $(\eta_{1}^{\dagger})^2\eta_{2}H$ & -- \\
$\chi_{2}\,\eta_{2}\,\psi_{1}\,s_{2}$ & $\chi_{2}\,\eta_{2}$\ (T3+T1-1,\,$\mathbb{Z}_2$) & 1 & $\chi_{2}\,\eta_{2}\,\psi_{1}\,s_{2}$ & 2 & $s_{2}\psi_{1}^2$ & -- \\
$\eta_{1}\,\eta_{2}\,\eta_{3}\,\psi_{1}$ & $\eta_{1}\,\eta_{3}\,\psi_{1}$\ (T3,\,U) & 2 & $\eta_{2}\,\psi_{1}$ & 2 & $(\eta_{1}^{\dagger})^2\eta_{2}H$, $\eta_{1}\eta_{2}^{\dagger}\eta_{3}^{\dagger}H$, $\boldsymbol{\eta_{1}^{\dagger}\eta_{2}^{\dagger}\eta_{3}H}$, $\boldsymbol{\eta_{2}(\eta_{3}^{\dagger})^2H}$ & $\boldsymbol{\eta_{1}(\eta_{2}^{\dagger})^2\eta_{3}}$, $\boldsymbol{\eta_{1}^2(\eta_{3}^{\dagger})^2}$ \\
$\eta_{1}\,\eta_{3}\,\psi_{1}\,s_{2}$ & $\eta_{1}\,\eta_{3}\,\psi_{1}$\ (T3,\,U) & 2 & $\psi_{1}\,s_{2}$ & 2 & $\boldsymbol{s_{2}\eta_{1}\eta_{3}^{\dagger}}$, $\boldsymbol{s_{2}\psi_{1}^2}$ & $\boldsymbol{\eta_{1}^2(\eta_{3}^{\dagger})^2}$ \\*
\midrule
\multicolumn{7}{@{}l}{$\mathbb{Z}_5$, four fields}\\*[1pt]
$S_{1}\,\eta_{2}\,\eta_{3}\,\psi_{2}$ & $\eta_{2}\,\eta_{3}\,\psi_{2}$\ (T3,\,U) & 2 & $S_{1}\,\psi_{2}$ & 2 & $(S_{1}^*)^2\eta_{3}^{\dagger}H$, $S_{1}^2\eta_{2}^{\dagger}H$, $\boldsymbol{S_{1}\eta_{2}\eta_{3}^{\dagger}}$, $\boldsymbol{S_{1}\psi_{2}^2}$ & -- \\
$\eta_{1}\,\eta_{2}\,\eta_{3}\,\psi_{2}$ & $\eta_{2}\,\eta_{3}\,\psi_{2}$\ (T3,\,U) & 2 & $\psi_{2}$ & 1 & $\eta_{1}(\eta_{3}^{\dagger})^2H$, $\eta_{1}^{\dagger}\eta_{2}^{\dagger}\eta_{3}H$, $\boldsymbol{(\eta_{1}^{\dagger})^2\eta_{2}H}$ & $\boldsymbol{\eta_{1}(\eta_{2}^{\dagger})^2\eta_{3}}$ \\*
\midrule
\multicolumn{7}{@{}l}{$\mathbb{Z}_6$, three fields}\\*[1pt]
$S_{2}\,\chi_{3}\,\eta_{3}$ & $\chi_{3}\,\eta_{3}$\ (T3,\,$\mathbb{Z}_2$) & 1 & $S_{2}\,\chi_{3}\,\eta_{3}$ & 2 & $S_{2}^3$ & -- \\*
\midrule
\multicolumn{7}{@{}l}{$\mathbb{Z}_6$, four fields}\\*[1pt]
$F_{2}\,S_{2}\,\chi_{3}\,\eta_{3}$ & $\chi_{3}\,\eta_{3}$\ (T3,\,$\mathbb{Z}_2$) & 1 & $S_{2}\,\chi_{3}\,\eta_{3}$ & 2 & $S_{2}^3$ & -- \\
$F_{3}\,S_{1}\,\chi_{3}\,s_{3}$ & $F_{3}\,\chi_{3}\,s_{3}$\ (T1-3,\,$\mathbb{Z}_2$) & 1 & $F_{3}\,S_{1}\,\chi_{3}\,s_{3}$ & 2 & -- & $S_{1}^3s_{3}$ \\
$F_{3}\,S_{2}\,\chi_{3}\,\eta_{3}$ & $\chi_{3}\,\eta_{3}$\ (T3,\,$\mathbb{Z}_2$) & 1 & $F_{3}\,S_{2}\,\chi_{3}\,\eta_{3}$ & 2 & $S_{2}^3$ & -- \\
$F_{3}\,S_{2}\,\chi_{3}\,s_{3}$ & $F_{3}\,\chi_{3}\,s_{3}$\ (T1-3,\,$\mathbb{Z}_2$) & 1 & $F_{3}\,S_{2}\,\chi_{3}\,s_{3}$ & 2 & $S_{2}^3$ & -- \\
$S_{1}\,S_{2}\,\chi_{3}\,\eta_{3}$ & $\chi_{3}\,\eta_{3}$\ (T3,\,$\mathbb{Z}_2$) & 1 & $S_{1}\,S_{2}\,\chi_{3}\,\eta_{3}$ & 3 & $S_{1}S_{2}\eta_{3}^{\dagger}H$, $S_{1}^*S_{2}^*\eta_{3}^{\dagger}H$, $S_{1}^2S_{2}^*$, $S_{2}^3$ & $S_{1}^2S_{2}^2$ \\
$S_{1}\,\chi_{3}\,\eta_{1}\,\eta_{3}$ & $\chi_{3}\,\eta_{3}$\ (T3,\,$\mathbb{Z}_2$) & 1 & $S_{1}\,\chi_{3}\,\eta_{1}\,\eta_{3}$ & 2 & -- & $S_{1}^2\eta_{1}\eta_{3}^{\dagger}$ \\
$S_{1}\,\chi_{3}\,\eta_{2}\,\eta_{3}$ & $\chi_{3}\,\eta_{3}$\ (T3,\,$\mathbb{Z}_2$) & 1 & $S_{1}\,\chi_{3}\,\eta_{3}$ & 2 & $S_{1}\eta_{2}\eta_{3}^{\dagger}$, $S_{1}^2\eta_{2}^{\dagger}H$ & -- \\
$S_{1}\,\chi_{3}\,\eta_{3}\,s_{3}$ & $\chi_{3}\,\eta_{3}$\ (T3+T1-1,\,$\mathbb{Z}_2$) & 1 & $S_{1}\,\chi_{3}\,\eta_{3}\,s_{3}$ & 2 & -- & $S_{1}^3s_{3}$ \\
$S_{1}\,\eta_{2}\,\eta_{4}\,\psi_{2}$ & $\eta_{2}\,\eta_{4}\,\psi_{2}$\ (T3,\,U) & 2 & $S_{1}\,\psi_{2}$ & 2 & $(S_{1}^*)^2\eta_{4}^{\dagger}H$, $S_{1}^2\eta_{2}^{\dagger}H$, $\boldsymbol{(\eta_{2}^{\dagger})^2\eta_{4}H}$, $\boldsymbol{\eta_{2}(\eta_{4}^{\dagger})^2H}$ & $\boldsymbol{S_{1}^2\eta_{2}\eta_{4}^{\dagger}}$ \\
$S_{2}\,\chi_{3}\,\eta_{1}\,\eta_{3}$ & $\chi_{3}\,\eta_{3}$\ (T3,\,$\mathbb{Z}_2$) & 1 & $S_{2}\,\chi_{3}\,\eta_{3}$ & 2 & $S_{2}\eta_{1}\eta_{3}^{\dagger}$, $S_{2}^3$ & $S_{2}^2\eta_{1}^{\dagger}\eta_{3}$ \\
$S_{2}\,\chi_{3}\,\eta_{2}\,\eta_{3}$ & $\chi_{3}\,\eta_{3}$\ (T3,\,$\mathbb{Z}_2$) & 1 & $S_{2}\,\chi_{3}\,\eta_{2}\,\eta_{3}$ & 2 & $(S_{2}^*)^2\eta_{2}^{\dagger}H$, $S_{2}^3$ & -- \\
$S_{2}\,\chi_{3}\,\eta_{3}\,\psi_{1}$ & $\chi_{3}\,\eta_{3}$\ (T3,\,$\mathbb{Z}_2$) & 1 & $S_{2}\,\chi_{3}\,\eta_{3}\,\psi_{1}$ & 3 & $S_{2}\bar{\psi}_{1}^2$, $S_{2}\psi_{1}\chi_{3}$, $S_{2}^3$ & -- \\
$S_{2}\,\chi_{3}\,\eta_{3}\,s_{3}$ & $\chi_{3}\,\eta_{3}$\ (T3+T1-1,\,$\mathbb{Z}_2$) & 1 & $S_{2}\,\chi_{3}\,\eta_{3}\,s_{3}$ & 2 & $S_{2}^3$ & -- \\
$S_{2}\,\eta_{1}\,\eta_{5}\,\psi_{1}$ & $\eta_{1}\,\eta_{5}\,\psi_{1}$\ (T3,\,U) & 2 & $S_{2}\,\psi_{1}$ & 2 & $S_{2}\bar{\psi}_{1}^2$, $S_{2}\eta_{1}^{\dagger}\eta_{5}$, $\boldsymbol{S_{2}^3}$ & $\boldsymbol{S_{2}^2\eta_{1}\eta_{5}^{\dagger}}$ \\
$\eta_{1}\,\eta_{2}\,\eta_{5}\,\psi_{1}$ & $\eta_{1}\,\eta_{5}\,\psi_{1}$\ (T3,\,U) & 2 & $\psi_{1}$ & 1 & $(\eta_{1}^{\dagger})^2\eta_{2}H$, $\eta_{1}\eta_{2}^{\dagger}\eta_{5}^{\dagger}H$ & $\boldsymbol{\eta_{2}^2(\eta_{5}^{\dagger})^2}$ \\
$\eta_{1}\,\eta_{3}\,\eta_{5}\,\psi_{1}$ & $\eta_{1}\,\eta_{5}\,\psi_{1}$\ (T3,\,U) & 2 & $\eta_{3}\,\psi_{1}$ & 2 & -- & $\eta_{1}^2\eta_{3}^{\dagger}\eta_{5}^{\dagger}$, $\boldsymbol{\eta_{1}(\eta_{3}^{\dagger})^2\eta_{5}}$, $\boldsymbol{\eta_{1}\eta_{3}(\eta_{5}^{\dagger})^2}$ \\
$\eta_{2}\,\eta_{3}\,\eta_{4}\,\psi_{2}$ & $\eta_{2}\,\eta_{4}\,\psi_{2}$\ (T3,\,U) & 2 & $\eta_{3}\,\psi_{2}$ & 2 & $\boldsymbol{(\eta_{2}^{\dagger})^2\eta_{4}H}$, $\boldsymbol{\eta_{2}(\eta_{4}^{\dagger})^2H}$ & $\boldsymbol{\eta_{2}(\eta_{3}^{\dagger})^2\eta_{4}}$ \\
$\eta_{2}\,\eta_{4}\,\psi_{2}\,s_{3}$ & $\eta_{2}\,\eta_{4}\,\psi_{2}$\ (T3,\,U) & 2 & $\psi_{2}\,s_{3}$ & 2 & $\boldsymbol{(\eta_{2}^{\dagger})^2\eta_{4}H}$, $\boldsymbol{\eta_{2}(\eta_{4}^{\dagger})^2H}$ & -- \\*
\midrule
\multicolumn{7}{@{}l}{$\mathbb{Z}_7$, four fields}\\*[1pt]
$\eta_{1}\,\eta_{2}\,\eta_{5}\,\psi_{2}$ & $\eta_{2}\,\eta_{5}\,\psi_{2}$\ (T3,\,U) & 2 & $\psi_{2}$ & 1 & $(\eta_{1}^{\dagger})^2\eta_{2}H$ & $\boldsymbol{\eta_{1}\eta_{2}(\eta_{5}^{\dagger})^2}$ \\*
\midrule
\multicolumn{7}{@{}l}{$\mathbb{Z}_8$, four fields}\\*[1pt]
$S_{1}\,S_{2}\,\chi_{4}\,\eta_{4}$ & $\chi_{4}\,\eta_{4}$\ (T3,\,$\mathbb{Z}_2$) & 1 & $S_{1}\,S_{2}\,\chi_{4}\,\eta_{4}$ & 3 & $(S_{2}^*)^2\eta_{4}^{\dagger}H$, $S_{1}^2S_{2}^*$, $S_{2}^2\eta_{4}^{\dagger}H$ & $S_{2}^4$ \\
$S_{1}\,S_{3}\,\chi_{4}\,\eta_{4}$ & $\chi_{4}\,\eta_{4}$\ (T3,\,$\mathbb{Z}_2$) & 1 & $S_{1}\,S_{3}\,\chi_{4}\,\eta_{4}$ & 3 & $S_{1}S_{3}\eta_{4}^{\dagger}H$, $S_{1}^*S_{3}^*\eta_{4}^{\dagger}H$ & $S_{1}(S_{3}^*)^3$, $S_{1}^2S_{3}^2$, $S_{1}^3S_{3}^*$ \\
$S_{1}\,\chi_{4}\,\eta_{2}\,\eta_{4}$ & $\chi_{4}\,\eta_{4}$\ (T3,\,$\mathbb{Z}_2$) & 1 & $S_{1}\,\chi_{4}\,\eta_{4}$ & 2 & $(\eta_{2}^{\dagger})^2\eta_{4}H$, $S_{1}^2\eta_{2}^{\dagger}H$ & $S_{1}^2\eta_{2}\eta_{4}^{\dagger}$ \\
$S_{1}\,\eta_{2}\,\eta_{6}\,\psi_{2}$ & $\eta_{2}\,\eta_{6}\,\psi_{2}$\ (T3,\,U) & 2 & $S_{1}\,\psi_{2}$ & 2 & $(S_{1}^*)^2\eta_{6}^{\dagger}H$, $S_{1}^2\eta_{2}^{\dagger}H$ & $\boldsymbol{\eta_{2}^2(\eta_{6}^{\dagger})^2}$ \\
$S_{2}\,\chi_{4}\,\eta_{4}\,\psi_{1}$ & $\chi_{4}\,\eta_{4}$\ (T3,\,$\mathbb{Z}_2$) & 1 & $S_{2}\,\chi_{4}\,\eta_{4}\,\psi_{1}$ & 3 & $(S_{2}^*)^2\eta_{4}^{\dagger}H$, $S_{2}\bar{\psi}_{1}^2$, $S_{2}^2\eta_{4}^{\dagger}H$ & $S_{2}^4$ \\
$S_{2}\,\eta_{1}\,\eta_{7}\,\psi_{1}$ & $\eta_{1}\,\eta_{7}\,\psi_{1}$\ (T3,\,U) & 2 & $S_{2}\,\psi_{1}$ & 2 & $S_{2}\bar{\psi}_{1}^2$, $S_{2}\eta_{1}^{\dagger}\eta_{7}$ & $\boldsymbol{S_{2}^4}$ \\
$\eta_{1}\,\eta_{3}\,\eta_{5}\,\psi_{3}$ & $\eta_{3}\,\eta_{5}\,\psi_{3}$\ (T3,\,U) & 2 & $\psi_{3}$ & 1 & -- & $\boldsymbol{\eta_{1}(\eta_{3}^{\dagger})^2\eta_{5}}$, $\boldsymbol{\eta_{1}^2(\eta_{5}^{\dagger})^2}$ \\*
\end{longtable}
\endgroup

\section{Models with five fields}
\label{app:cat5}
Table~\ref{tab:cat5} lists the 325 viable models with five fields in compact form. For each model it gives the neutrino mass mechanism (U: generalized; Z: $\Z2$-type; U+Z: both), the number $n_\nu$ of massive neutrinos with one copy of each field, and $k_{\max}$, the maximal number of simultaneously stable DM particles. The features of these models are discussed in section~\ref{sec:byN}.

\begingroup\footnotesize\setlength{\tabcolsep}{2.5pt}\renewcommand{\arraystretch}{1.1}\setlength{\LTcapwidth}{\textwidth}
\begin{longtable}{@{}>{\raggedright\arraybackslash}p{2.35cm}ccc@{\hspace{0.7em}\vrule width 0.4pt\hspace{0.7em}}>{\raggedright\arraybackslash}p{2.35cm}ccc@{\hspace{0.7em}\vrule width 0.4pt\hspace{0.7em}}>{\raggedright\arraybackslash}p{2.35cm}ccc@{}}
\caption{Viable one-loop models with five fields, with the neutrino mass mechanism (U: generalized; Z: $\mathbb{Z}_2$-type; U+Z: both), the number $n_\nu$ of massive neutrinos and $k_{\max}$, the maximal number of simultaneously stable DM particles.}\label{tab:cat5}\\
\toprule
fields & mech. & $n_\nu$ & $k_{\max}$ & fields & mech. & $n_\nu$ & $k_{\max}$ & fields & mech. & $n_\nu$ & $k_{\max}$ \\
\midrule
\endfirsthead
\multicolumn{12}{@{}l}{\small\emph{Table~\ref{tab:cat5} (continued)}}\\[2pt]
\toprule
fields & mech. & $n_\nu$ & $k_{\max}$ & fields & mech. & $n_\nu$ & $k_{\max}$ & fields & mech. & $n_\nu$ & $k_{\max}$ \\
\midrule
\endhead
\bottomrule
\endfoot
\multicolumn{12}{@{}l}{$\mathbb{Z}_3$ (3 models)}\\*[1pt]
$F_{1}\,F_{2}\,S_{1}\,\eta_{1}\,\psi_{1}$ & U & 2 & 1 & $F_{1}\,F_{2}\,\eta_{1}\,\eta_{2}\,\psi_{1}$ & U & 2 & 1 & $F_{1}\,S_{1}\,\eta_{1}\,\eta_{2}\,\psi_{1}$ & U & 2 & 1 \\*
\midrule
\multicolumn{12}{@{}l}{$\mathbb{Z}_4$ (50 models)}\\*[1pt]
$F_{1}\,F_{2}\,F_{3}\,S_{1}\,\psi_{1}$ & U & 2 & 1 & $F_{1}\,F_{2}\,S_{1}\,\chi_{2}\,\eta_{2}$ & Z & 1 & 2 & $F_{1}\,F_{2}\,S_{1}\,\chi_{2}\,s_{2}$ & Z & 1 & 2 \\
$F_{1}\,F_{2}\,S_{1}\,\eta_{3}\,\psi_{1}$ & U & 2 & 1 & $F_{1}\,F_{2}\,\chi_{2}\,\eta_{2}\,\psi_{1}$ & Z & 1 & 2 & $F_{1}\,F_{2}\,\chi_{2}\,\psi_{1}\,s_{2}$ & Z & 1 & 2 \\
$F_{1}\,F_{2}\,\eta_{1}\,\eta_{3}\,\psi_{1}$ & U & 2 & 1 & $F_{1}\,F_{3}\,S_{1}\,\chi_{2}\,\eta_{2}$ & Z & 1 & 2 & $F_{1}\,F_{3}\,S_{1}\,\chi_{2}\,\psi_{1}$ & U & 2 & 2 \\
$F_{1}\,F_{3}\,S_{1}\,\eta_{1}\,\psi_{1}$ & U & 2 & 1 & $F_{1}\,F_{3}\,S_{1}\,\eta_{2}\,\psi_{1}$ & U & 2 & 2 & $F_{1}\,F_{3}\,S_{1}\,\psi_{1}\,s_{2}$ & U & 2 & 2 \\
$F_{1}\,F_{3}\,\chi_{2}\,\eta_{2}\,\psi_{1}$ & Z & 1 & 2 & $F_{1}\,F_{3}\,\eta_{1}\,\eta_{3}\,\psi_{1}$ & U & 2 & 1 & $F_{1}\,S_{1}\,\chi_{2}\,\eta_{1}\,\eta_{2}$ & Z & 1 & 2 \\
$F_{1}\,S_{1}\,\chi_{2}\,\eta_{2}\,\eta_{3}$ & Z & 1 & 2 & $F_{1}\,S_{1}\,\chi_{2}\,\eta_{2}\,\psi_{1}$ & Z & 1 & 2 & $F_{1}\,S_{1}\,\chi_{2}\,\eta_{2}\,s_{2}$ & Z & 1 & 2 \\
$F_{1}\,S_{1}\,\chi_{2}\,\eta_{3}\,\psi_{1}$ & U & 2 & 2 & $F_{1}\,S_{1}\,\eta_{1}\,\eta_{3}\,\psi_{1}$ & U & 2 & 1 & $F_{1}\,S_{1}\,\eta_{2}\,\eta_{3}\,\psi_{1}$ & U & 2 & 2 \\
$F_{1}\,S_{1}\,\eta_{3}\,\psi_{1}\,s_{2}$ & U & 2 & 2 & $F_{1}\,\chi_{2}\,\eta_{1}\,\eta_{2}\,\psi_{1}$ & Z & 1 & 2 & $F_{1}\,\chi_{2}\,\eta_{1}\,\eta_{3}\,\psi_{1}$ & U & 2 & 2 \\
$F_{1}\,\chi_{2}\,\eta_{2}\,\eta_{3}\,\psi_{1}$ & Z & 1 & 2 & $F_{1}\,\chi_{2}\,\eta_{2}\,\psi_{1}\,s_{2}$ & Z & 1 & 2 & $F_{1}\,\eta_{1}\,\eta_{2}\,\eta_{3}\,\psi_{1}$ & U & 2 & 2 \\
$F_{1}\,\eta_{1}\,\eta_{3}\,\psi_{1}\,s_{2}$ & U & 2 & 2 & $F_{2}\,S_{1}\,\chi_{2}\,\eta_{1}\,\eta_{2}$ & Z & 1 & 2 & $F_{2}\,S_{1}\,\chi_{2}\,\eta_{1}\,s_{2}$ & Z & 1 & 2 \\
$F_{2}\,S_{1}\,\chi_{2}\,\eta_{2}\,\psi_{1}$ & Z & 1 & 2 & $F_{2}\,S_{1}\,\chi_{2}\,\eta_{2}\,s_{2}$ & Z & 2 & 2 & $F_{2}\,S_{1}\,\chi_{2}\,\psi_{1}\,s_{2}$ & Z & 1 & 2 \\
$F_{2}\,S_{1}\,\eta_{1}\,\eta_{3}\,\psi_{1}$ & U & 2 & 1 & $F_{2}\,\chi_{2}\,\eta_{1}\,\eta_{2}\,\psi_{1}$ & Z & 1 & 2 & $F_{2}\,\chi_{2}\,\eta_{1}\,\eta_{3}\,\psi_{1}$ & U & 2 & 2 \\
$F_{2}\,\chi_{2}\,\eta_{1}\,\psi_{1}\,s_{2}$ & Z & 1 & 2 & $F_{2}\,\chi_{2}\,\eta_{2}\,\psi_{1}\,s_{2}$ & Z & 2 & 2 & $F_{2}\,\eta_{1}\,\eta_{2}\,\eta_{3}\,\psi_{1}$ & U & 2 & 2 \\
$F_{2}\,\eta_{1}\,\eta_{3}\,\psi_{1}\,s_{2}$ & U & 2 & 2 & $S_{1}\,\chi_{2}\,\eta_{1}\,\eta_{2}\,\eta_{3}$ & Z & 1 & 2 & $S_{1}\,\chi_{2}\,\eta_{1}\,\eta_{2}\,\psi_{1}$ & Z & 1 & 2 \\
$S_{1}\,\chi_{2}\,\eta_{1}\,\eta_{2}\,s_{2}$ & Z & 1 & 2 & $S_{1}\,\chi_{2}\,\eta_{1}\,\eta_{3}\,\psi_{1}$ & U & 2 & 2 & $S_{1}\,\chi_{2}\,\eta_{2}\,\psi_{1}\,s_{2}$ & Z & 1 & 2 \\
$S_{1}\,\eta_{1}\,\eta_{2}\,\eta_{3}\,\psi_{1}$ & U & 2 & 2 & $S_{1}\,\eta_{1}\,\eta_{3}\,\psi_{1}\,s_{2}$ & U & 2 & 2 & $\chi_{2}\,\eta_{1}\,\eta_{2}\,\eta_{3}\,\psi_{1}$ & U+Z & 3 & 2 \\
$\chi_{2}\,\eta_{1}\,\eta_{2}\,\psi_{1}\,s_{2}$ & Z & 1 & 2 & $\eta_{1}\,\eta_{2}\,\eta_{3}\,\psi_{1}\,s_{2}$ & U & 2 & 2 &  &  &  &  \\*
\midrule
\multicolumn{12}{@{}l}{$\mathbb{Z}_5$ (19 models)}\\*[1pt]
$F_{1}\,F_{4}\,S_{1}\,S_{2}\,\psi_{1}$ & U & 2 & 2 & $F_{1}\,F_{4}\,S_{1}\,\psi_{1}\,\psi_{2}$ & U & 2 & 2 & $F_{1}\,S_{1}\,S_{2}\,\eta_{4}\,\psi_{1}$ & U & 2 & 2 \\
$F_{1}\,S_{1}\,\eta_{2}\,\eta_{3}\,\psi_{2}$ & U & 2 & 2 & $F_{1}\,S_{1}\,\eta_{2}\,\eta_{4}\,\psi_{1}$ & U & 2 & 1 & $F_{1}\,S_{1}\,\eta_{4}\,\psi_{1}\,\psi_{2}$ & U & 2 & 2 \\
$F_{1}\,S_{2}\,\eta_{1}\,\eta_{4}\,\psi_{1}$ & U & 2 & 2 & $F_{1}\,\eta_{1}\,\eta_{2}\,\eta_{3}\,\psi_{2}$ & U & 2 & 1 & $F_{1}\,\eta_{1}\,\eta_{2}\,\eta_{4}\,\psi_{1}$ & U & 2 & 1 \\
$F_{1}\,\eta_{1}\,\eta_{3}\,\eta_{4}\,\psi_{1}$ & U & 2 & 1 & $F_{1}\,\eta_{2}\,\eta_{3}\,\eta_{4}\,\psi_{2}$ & U & 2 & 1 & $F_{1}\,\eta_{2}\,\eta_{3}\,\psi_{1}\,\psi_{2}$ & U & 2 & 2 \\
$S_{1}\,S_{2}\,\eta_{1}\,\eta_{4}\,\psi_{1}$ & U & 2 & 2 & $S_{1}\,\eta_{1}\,\eta_{2}\,\eta_{3}\,\psi_{2}$ & U & 2 & 2 & $S_{1}\,\eta_{1}\,\eta_{2}\,\eta_{4}\,\psi_{1}$ & U & 2 & 1 \\
$S_{1}\,\eta_{1}\,\eta_{4}\,\psi_{1}\,\psi_{2}$ & U & 2 & 2 & $S_{1}\,\eta_{2}\,\eta_{3}\,\psi_{1}\,\psi_{2}$ & U & 2 & 2 & $\eta_{1}\,\eta_{2}\,\eta_{3}\,\eta_{4}\,\psi_{1}$ & U & 2 & 1 \\
$\eta_{1}\,\eta_{2}\,\eta_{3}\,\psi_{1}\,\psi_{2}$ & U & 2 & 2 &  &  &  &  &  &  &  &  \\*
\midrule
\multicolumn{12}{@{}l}{$\mathbb{Z}_6$ (136 models)}\\*[1pt]
$F_{1}\,F_{3}\,S_{1}\,\chi_{3}\,s_{3}$ & Z & 1 & 2 & $F_{1}\,F_{3}\,S_{2}\,\chi_{3}\,\eta_{3}$ & Z & 1 & 2 & $F_{1}\,F_{3}\,S_{2}\,\chi_{3}\,s_{3}$ & Z & 1 & 2 \\
$F_{1}\,F_{5}\,S_{1}\,S_{2}\,\psi_{1}$ & U & 2 & 2 & $F_{1}\,F_{5}\,S_{1}\,\psi_{1}\,s_{3}$ & U & 2 & 2 & $F_{1}\,S_{1}\,S_{2}\,\chi_{3}\,\eta_{3}$ & Z & 1 & 3 \\
$F_{1}\,S_{1}\,S_{2}\,\eta_{5}\,\psi_{1}$ & U & 2 & 2 & $F_{1}\,S_{1}\,\chi_{3}\,\eta_{1}\,\eta_{3}$ & Z & 1 & 2 & $F_{1}\,S_{1}\,\chi_{3}\,\eta_{2}\,\eta_{3}$ & Z & 1 & 2 \\
$F_{1}\,S_{1}\,\chi_{3}\,\eta_{3}\,\eta_{4}$ & Z & 1 & 2 & $F_{1}\,S_{1}\,\chi_{3}\,\eta_{3}\,\eta_{5}$ & Z & 1 & 2 & $F_{1}\,S_{1}\,\chi_{3}\,\eta_{3}\,s_{3}$ & Z & 1 & 2 \\
$F_{1}\,S_{1}\,\eta_{2}\,\eta_{4}\,\psi_{2}$ & U & 2 & 2 & $F_{1}\,S_{1}\,\eta_{2}\,\eta_{5}\,\psi_{1}$ & U & 2 & 1 & $F_{1}\,S_{1}\,\eta_{3}\,\eta_{5}\,\psi_{1}$ & U & 2 & 2 \\
$F_{1}\,S_{1}\,\eta_{5}\,\psi_{1}\,s_{3}$ & U & 2 & 2 & $F_{1}\,S_{2}\,\chi_{3}\,\eta_{1}\,\eta_{3}$ & Z & 1 & 2 & $F_{1}\,S_{2}\,\chi_{3}\,\eta_{2}\,\eta_{3}$ & Z & 1 & 2 \\
$F_{1}\,S_{2}\,\chi_{3}\,\eta_{3}\,\psi_{1}$ & Z & 1 & 3 & $F_{1}\,S_{2}\,\eta_{1}\,\eta_{5}\,\psi_{1}$ & U & 2 & 2 & $F_{1}\,\chi_{3}\,\eta_{1}\,\eta_{3}\,\psi_{2}$ & Z & 1 & 2 \\
$F_{1}\,\chi_{3}\,\eta_{2}\,\eta_{4}\,\psi_{2}$ & U & 2 & 2 & $F_{1}\,\eta_{1}\,\eta_{2}\,\eta_{5}\,\psi_{1}$ & U & 2 & 1 & $F_{1}\,\eta_{1}\,\eta_{3}\,\eta_{5}\,\psi_{1}$ & U & 2 & 2 \\
$F_{1}\,\eta_{1}\,\eta_{4}\,\eta_{5}\,\psi_{1}$ & U & 2 & 1 & $F_{1}\,\eta_{2}\,\eta_{3}\,\eta_{4}\,\psi_{2}$ & U & 2 & 2 & $F_{1}\,\eta_{2}\,\eta_{4}\,\psi_{1}\,\psi_{2}$ & U & 2 & 2 \\
$F_{2}\,F_{3}\,S_{1}\,\chi_{3}\,s_{3}$ & Z & 1 & 2 & $F_{2}\,F_{3}\,S_{2}\,\chi_{3}\,\eta_{3}$ & Z & 1 & 2 & $F_{2}\,F_{3}\,S_{2}\,\chi_{3}\,s_{3}$ & Z & 1 & 2 \\
$F_{2}\,F_{4}\,S_{1}\,S_{2}\,\psi_{2}$ & U & 2 & 2 & $F_{2}\,F_{4}\,S_{2}\,\chi_{3}\,\eta_{3}$ & Z & 1 & 2 & $F_{2}\,F_{4}\,S_{2}\,\eta_{3}\,\psi_{2}$ & U & 2 & 2 \\
$F_{2}\,F_{4}\,S_{2}\,\psi_{1}\,\psi_{2}$ & U & 2 & 2 & $F_{2}\,F_{4}\,S_{2}\,\psi_{2}\,s_{3}$ & U & 2 & 2 & $F_{2}\,S_{1}\,S_{2}\,\chi_{3}\,\eta_{3}$ & Z & 1 & 3 \\
$F_{2}\,S_{1}\,S_{2}\,\eta_{4}\,\psi_{2}$ & U & 2 & 2 & $F_{2}\,S_{1}\,\chi_{3}\,\eta_{1}\,\eta_{3}$ & Z & 1 & 2 & $F_{2}\,S_{1}\,\chi_{3}\,\eta_{2}\,\eta_{3}$ & Z & 1 & 2 \\
$F_{2}\,S_{1}\,\eta_{2}\,\eta_{4}\,\psi_{2}$ & U & 2 & 2 & $F_{2}\,S_{2}\,\chi_{3}\,\eta_{1}\,\eta_{3}$ & Z & 1 & 2 & $F_{2}\,S_{2}\,\chi_{3}\,\eta_{2}\,\eta_{3}$ & Z & 1 & 2 \\
$F_{2}\,S_{2}\,\chi_{3}\,\eta_{3}\,\eta_{4}$ & Z & 1 & 2 & $F_{2}\,S_{2}\,\chi_{3}\,\eta_{3}\,\eta_{5}$ & Z & 1 & 2 & $F_{2}\,S_{2}\,\chi_{3}\,\eta_{3}\,\psi_{1}$ & Z & 1 & 3 \\
$F_{2}\,S_{2}\,\chi_{3}\,\eta_{3}\,\psi_{2}$ & Z & 1 & 2 & $F_{2}\,S_{2}\,\chi_{3}\,\eta_{3}\,s_{3}$ & Z & 1 & 2 & $F_{2}\,S_{2}\,\eta_{1}\,\eta_{5}\,\psi_{1}$ & U & 2 & 2 \\
$F_{2}\,S_{2}\,\eta_{3}\,\eta_{4}\,\psi_{2}$ & U & 2 & 2 & $F_{2}\,S_{2}\,\eta_{4}\,\psi_{1}\,\psi_{2}$ & U & 2 & 2 & $F_{2}\,S_{2}\,\eta_{4}\,\psi_{2}\,s_{3}$ & U & 2 & 2 \\
$F_{2}\,\chi_{3}\,\eta_{1}\,\eta_{5}\,\psi_{1}$ & U & 2 & 2 & $F_{2}\,\chi_{3}\,\eta_{2}\,\eta_{3}\,\psi_{2}$ & Z & 1 & 2 & $F_{2}\,\chi_{3}\,\eta_{3}\,\eta_{5}\,\psi_{1}$ & Z & 1 & 2 \\
$F_{2}\,\eta_{1}\,\eta_{2}\,\eta_{5}\,\psi_{1}$ & U & 2 & 1 & $F_{2}\,\eta_{1}\,\eta_{3}\,\eta_{5}\,\psi_{1}$ & U & 2 & 2 & $F_{2}\,\eta_{1}\,\eta_{4}\,\eta_{5}\,\psi_{1}$ & U & 2 & 1 \\
$F_{2}\,\eta_{2}\,\eta_{3}\,\eta_{4}\,\psi_{2}$ & U & 2 & 2 & $F_{2}\,\eta_{2}\,\eta_{4}\,\psi_{2}\,s_{3}$ & U & 2 & 2 & $F_{3}\,S_{1}\,S_{2}\,\chi_{3}\,\eta_{3}$ & Z & 1 & 3 \\
$F_{3}\,S_{1}\,S_{2}\,\chi_{3}\,s_{3}$ & Z & 1 & 3 & $F_{3}\,S_{1}\,\chi_{3}\,\eta_{1}\,\eta_{3}$ & Z & 1 & 2 & $F_{3}\,S_{1}\,\chi_{3}\,\eta_{1}\,s_{3}$ & Z & 1 & 2 \\
$F_{3}\,S_{1}\,\chi_{3}\,\eta_{2}\,\eta_{3}$ & Z & 1 & 2 & $F_{3}\,S_{1}\,\chi_{3}\,\eta_{2}\,s_{3}$ & Z & 1 & 2 & $F_{3}\,S_{1}\,\chi_{3}\,\eta_{3}\,s_{3}$ & Z & 2 & 2 \\
$F_{3}\,S_{1}\,\chi_{3}\,\psi_{2}\,s_{3}$ & Z & 1 & 3 & $F_{3}\,S_{2}\,\chi_{3}\,\eta_{1}\,\eta_{3}$ & Z & 1 & 2 & $F_{3}\,S_{2}\,\chi_{3}\,\eta_{1}\,s_{3}$ & Z & 1 & 2 \\
$F_{3}\,S_{2}\,\chi_{3}\,\eta_{2}\,\eta_{3}$ & Z & 1 & 2 & $F_{3}\,S_{2}\,\chi_{3}\,\eta_{2}\,s_{3}$ & Z & 1 & 2 & $F_{3}\,S_{2}\,\chi_{3}\,\eta_{3}\,\psi_{1}$ & Z & 1 & 3 \\
$F_{3}\,S_{2}\,\chi_{3}\,\eta_{3}\,s_{3}$ & Z & 2 & 2 & $F_{3}\,S_{2}\,\chi_{3}\,\psi_{1}\,s_{3}$ & Z & 1 & 3 & $F_{3}\,\chi_{3}\,\eta_{2}\,\eta_{4}\,\psi_{2}$ & U & 2 & 2 \\
$F_{3}\,\eta_{1}\,\eta_{2}\,\eta_{5}\,\psi_{1}$ & U & 2 & 1 & $F_{3}\,\eta_{1}\,\eta_{3}\,\eta_{5}\,\psi_{1}$ & U & 2 & 2 & $F_{3}\,\eta_{2}\,\eta_{3}\,\eta_{4}\,\psi_{2}$ & U & 2 & 2 \\
$F_{3}\,\eta_{2}\,\eta_{4}\,\psi_{1}\,\psi_{2}$ & U & 2 & 2 & $F_{3}\,\eta_{2}\,\eta_{4}\,\psi_{2}\,s_{3}$ & U & 2 & 2 & $S_{1}\,S_{2}\,\chi_{3}\,\eta_{1}\,\eta_{3}$ & Z & 1 & 3 \\
$S_{1}\,S_{2}\,\chi_{3}\,\eta_{2}\,\eta_{3}$ & Z & 1 & 3 & $S_{1}\,S_{2}\,\chi_{3}\,\eta_{3}\,\psi_{1}$ & Z & 1 & 3 & $S_{1}\,S_{2}\,\chi_{3}\,\eta_{3}\,\psi_{2}$ & Z & 1 & 3 \\
$S_{1}\,S_{2}\,\chi_{3}\,\eta_{3}\,s_{3}$ & Z & 1 & 3 & $S_{1}\,S_{2}\,\eta_{1}\,\eta_{5}\,\psi_{1}$ & U & 2 & 2 & $S_{1}\,S_{2}\,\eta_{2}\,\eta_{4}\,\psi_{2}$ & U & 2 & 2 \\
$S_{1}\,\chi_{3}\,\eta_{1}\,\eta_{2}\,\eta_{3}$ & Z & 1 & 2 & $S_{1}\,\chi_{3}\,\eta_{1}\,\eta_{3}\,\eta_{4}$ & Z & 1 & 2 & $S_{1}\,\chi_{3}\,\eta_{1}\,\eta_{3}\,\eta_{5}$ & Z & 1 & 2 \\
$S_{1}\,\chi_{3}\,\eta_{1}\,\eta_{3}\,\psi_{1}$ & Z & 1 & 2 & $S_{1}\,\chi_{3}\,\eta_{1}\,\eta_{3}\,\psi_{2}$ & Z & 1 & 3 & $S_{1}\,\chi_{3}\,\eta_{1}\,\eta_{3}\,s_{3}$ & Z & 1 & 2 \\
$S_{1}\,\chi_{3}\,\eta_{2}\,\eta_{3}\,\eta_{4}$ & Z & 1 & 2 & $S_{1}\,\chi_{3}\,\eta_{2}\,\eta_{3}\,\psi_{2}$ & Z & 1 & 3 & $S_{1}\,\chi_{3}\,\eta_{2}\,\eta_{3}\,s_{3}$ & Z & 1 & 2 \\
$S_{1}\,\chi_{3}\,\eta_{2}\,\eta_{4}\,\psi_{2}$ & U & 2 & 3 & $S_{1}\,\chi_{3}\,\eta_{3}\,\psi_{2}\,s_{3}$ & Z & 1 & 3 & $S_{1}\,\eta_{1}\,\eta_{2}\,\eta_{4}\,\psi_{2}$ & U & 2 & 2 \\
$S_{1}\,\eta_{1}\,\eta_{2}\,\eta_{5}\,\psi_{1}$ & U & 2 & 1 & $S_{1}\,\eta_{1}\,\eta_{3}\,\eta_{5}\,\psi_{1}$ & U & 2 & 2 & $S_{1}\,\eta_{1}\,\eta_{5}\,\psi_{1}\,s_{3}$ & U & 2 & 2 \\
$S_{1}\,\eta_{2}\,\eta_{3}\,\eta_{4}\,\psi_{2}$ & U & 2 & 3 & $S_{1}\,\eta_{2}\,\eta_{4}\,\psi_{1}\,\psi_{2}$ & U & 2 & 2 & $S_{1}\,\eta_{2}\,\eta_{4}\,\psi_{2}\,s_{3}$ & U & 2 & 3 \\
$S_{2}\,\chi_{3}\,\eta_{1}\,\eta_{2}\,\eta_{3}$ & Z & 1 & 2 & $S_{2}\,\chi_{3}\,\eta_{1}\,\eta_{3}\,\eta_{4}$ & Z & 1 & 2 & $S_{2}\,\chi_{3}\,\eta_{1}\,\eta_{3}\,\eta_{5}$ & Z & 1 & 2 \\
$S_{2}\,\chi_{3}\,\eta_{1}\,\eta_{3}\,\psi_{1}$ & Z & 1 & 3 & $S_{2}\,\chi_{3}\,\eta_{1}\,\eta_{3}\,s_{3}$ & Z & 1 & 2 & $S_{2}\,\chi_{3}\,\eta_{1}\,\eta_{5}\,\psi_{1}$ & U & 2 & 3 \\
$S_{2}\,\chi_{3}\,\eta_{2}\,\eta_{3}\,\eta_{4}$ & Z & 1 & 2 & $S_{2}\,\chi_{3}\,\eta_{2}\,\eta_{3}\,\psi_{1}$ & Z & 1 & 3 & $S_{2}\,\chi_{3}\,\eta_{2}\,\eta_{3}\,\psi_{2}$ & Z & 1 & 2 \\
$S_{2}\,\chi_{3}\,\eta_{2}\,\eta_{3}\,s_{3}$ & Z & 1 & 2 & $S_{2}\,\chi_{3}\,\eta_{3}\,\psi_{1}\,s_{3}$ & Z & 1 & 3 & $S_{2}\,\eta_{1}\,\eta_{2}\,\eta_{5}\,\psi_{1}$ & U & 2 & 2 \\
$S_{2}\,\eta_{1}\,\eta_{3}\,\eta_{5}\,\psi_{1}$ & U & 2 & 3 & $S_{2}\,\eta_{1}\,\eta_{5}\,\psi_{1}\,s_{3}$ & U & 2 & 3 & $S_{2}\,\eta_{2}\,\eta_{3}\,\eta_{4}\,\psi_{2}$ & U & 2 & 2 \\
$S_{2}\,\eta_{2}\,\eta_{4}\,\psi_{1}\,\psi_{2}$ & U & 2 & 2 & $S_{2}\,\eta_{2}\,\eta_{4}\,\psi_{2}\,s_{3}$ & U & 2 & 2 & $\chi_{3}\,\eta_{1}\,\eta_{2}\,\eta_{3}\,\psi_{1}$ & Z & 1 & 2 \\
$\chi_{3}\,\eta_{1}\,\eta_{2}\,\eta_{3}\,\psi_{2}$ & Z & 1 & 2 & $\chi_{3}\,\eta_{1}\,\eta_{3}\,\eta_{5}\,\psi_{1}$ & U+Z & 3 & 2 & $\chi_{3}\,\eta_{2}\,\eta_{3}\,\eta_{4}\,\psi_{2}$ & U+Z & 3 & 2 \\
$\eta_{1}\,\eta_{2}\,\eta_{3}\,\eta_{4}\,\psi_{2}$ & U & 2 & 2 & $\eta_{1}\,\eta_{2}\,\eta_{3}\,\eta_{5}\,\psi_{1}$ & U & 2 & 2 & $\eta_{1}\,\eta_{2}\,\eta_{4}\,\eta_{5}\,\psi_{1}$ & U & 2 & 1 \\
$\eta_{1}\,\eta_{2}\,\eta_{4}\,\psi_{1}\,\psi_{2}$ & U & 2 & 2 & $\eta_{1}\,\eta_{2}\,\eta_{4}\,\psi_{2}\,s_{3}$ & U & 2 & 2 & $\eta_{1}\,\eta_{2}\,\eta_{5}\,\psi_{1}\,\psi_{2}$ & U & 2 & 2 \\
$\eta_{1}\,\eta_{2}\,\eta_{5}\,\psi_{1}\,s_{3}$ & U & 2 & 2 & $\eta_{1}\,\eta_{3}\,\eta_{5}\,\psi_{1}\,s_{3}$ & U & 2 & 2 & $\eta_{2}\,\eta_{3}\,\eta_{4}\,\psi_{2}\,s_{3}$ & U & 2 & 2 \\
$\eta_{2}\,\eta_{4}\,\psi_{1}\,\psi_{2}\,s_{3}$ & U & 2 & 3 &  &  &  &  &  &  &  &  \\*
\midrule
\multicolumn{12}{@{}l}{$\mathbb{Z}_7$ (23 models)}\\*[1pt]
$F_{1}\,F_{6}\,S_{1}\,S_{2}\,\psi_{1}$ & U & 2 & 2 & $F_{1}\,F_{6}\,S_{1}\,S_{3}\,\psi_{1}$ & U & 2 & 2 & $F_{1}\,S_{1}\,S_{2}\,\eta_{6}\,\psi_{1}$ & U & 2 & 2 \\
$F_{1}\,S_{1}\,S_{3}\,\eta_{6}\,\psi_{1}$ & U & 2 & 2 & $F_{1}\,\eta_{1}\,\eta_{2}\,\eta_{5}\,\psi_{2}$ & U & 2 & 1 & $F_{1}\,\eta_{1}\,\eta_{3}\,\eta_{6}\,\psi_{1}$ & U & 2 & 1 \\
$F_{1}\,\eta_{1}\,\eta_{4}\,\eta_{6}\,\psi_{1}$ & U & 2 & 1 & $F_{1}\,\eta_{2}\,\eta_{3}\,\eta_{4}\,\psi_{3}$ & U & 2 & 1 & $F_{1}\,\eta_{3}\,\eta_{4}\,\eta_{5}\,\psi_{3}$ & U & 2 & 1 \\
$S_{1}\,S_{2}\,\eta_{1}\,\eta_{6}\,\psi_{1}$ & U & 2 & 2 & $S_{1}\,S_{2}\,\eta_{2}\,\eta_{5}\,\psi_{2}$ & U & 2 & 2 & $S_{1}\,S_{2}\,\eta_{3}\,\eta_{4}\,\psi_{3}$ & U & 2 & 3 \\
$S_{1}\,\eta_{1}\,\eta_{2}\,\eta_{5}\,\psi_{2}$ & U & 2 & 2 & $S_{1}\,\eta_{1}\,\eta_{3}\,\eta_{4}\,\psi_{3}$ & U & 2 & 2 & $S_{1}\,\eta_{1}\,\eta_{3}\,\eta_{6}\,\psi_{1}$ & U & 2 & 1 \\
$S_{1}\,\eta_{2}\,\eta_{3}\,\eta_{4}\,\psi_{3}$ & U & 2 & 2 & $S_{1}\,\eta_{2}\,\eta_{3}\,\eta_{5}\,\psi_{2}$ & U & 2 & 2 & $S_{1}\,\eta_{2}\,\eta_{5}\,\psi_{2}\,\psi_{3}$ & U & 2 & 3 \\
$\eta_{1}\,\eta_{2}\,\eta_{3}\,\eta_{4}\,\psi_{3}$ & U & 2 & 1 & $\eta_{1}\,\eta_{2}\,\eta_{3}\,\eta_{5}\,\psi_{2}$ & U & 2 & 1 & $\eta_{1}\,\eta_{2}\,\eta_{5}\,\eta_{6}\,\psi_{1}$ & U & 2 & 1 \\
$\eta_{1}\,\eta_{2}\,\eta_{5}\,\eta_{6}\,\psi_{2}$ & U & 2 & 1 & $\eta_{1}\,\eta_{2}\,\eta_{5}\,\psi_{1}\,\psi_{2}$ & U & 2 & 2 &  &  &  &  \\*
\midrule
\multicolumn{12}{@{}l}{$\mathbb{Z}_8$ (94 models)}\\*[1pt]
$F_{1}\,F_{7}\,S_{1}\,S_{2}\,\psi_{1}$ & U & 2 & 2 & $F_{1}\,F_{7}\,S_{1}\,S_{3}\,\psi_{1}$ & U & 2 & 2 & $F_{1}\,S_{1}\,S_{2}\,\chi_{4}\,\eta_{4}$ & Z & 1 & 3 \\
$F_{1}\,S_{1}\,S_{2}\,\eta_{7}\,\psi_{1}$ & U & 2 & 2 & $F_{1}\,S_{1}\,S_{3}\,\chi_{4}\,\eta_{4}$ & Z & 1 & 3 & $F_{1}\,S_{1}\,S_{3}\,\eta_{7}\,\psi_{1}$ & U & 2 & 2 \\
$F_{1}\,S_{1}\,\chi_{4}\,\eta_{2}\,\eta_{4}$ & Z & 1 & 2 & $F_{1}\,S_{1}\,\chi_{4}\,\eta_{4}\,\eta_{6}$ & Z & 1 & 2 & $F_{1}\,S_{1}\,\eta_{2}\,\eta_{6}\,\psi_{2}$ & U & 2 & 2 \\
$F_{1}\,S_{2}\,\chi_{4}\,\eta_{4}\,\psi_{1}$ & Z & 1 & 3 & $F_{1}\,S_{2}\,\chi_{4}\,\eta_{4}\,\psi_{3}$ & Z & 1 & 3 & $F_{1}\,S_{2}\,\eta_{1}\,\eta_{7}\,\psi_{1}$ & U & 2 & 2 \\
$F_{1}\,\chi_{4}\,\eta_{2}\,\eta_{4}\,\psi_{3}$ & Z & 1 & 2 & $F_{1}\,\chi_{4}\,\eta_{4}\,\eta_{6}\,\psi_{1}$ & Z & 1 & 2 & $F_{1}\,\eta_{1}\,\eta_{3}\,\eta_{5}\,\psi_{3}$ & U & 2 & 1 \\
$F_{1}\,\eta_{1}\,\eta_{3}\,\eta_{7}\,\psi_{1}$ & U & 2 & 1 & $F_{1}\,\eta_{1}\,\eta_{5}\,\eta_{7}\,\psi_{1}$ & U & 2 & 1 & $F_{1}\,\eta_{2}\,\eta_{6}\,\psi_{1}\,\psi_{2}$ & U & 2 & 2 \\
$F_{2}\,F_{6}\,S_{1}\,S_{2}\,\psi_{2}$ & U & 2 & 2 & $F_{2}\,F_{6}\,S_{2}\,\psi_{1}\,\psi_{2}$ & U & 2 & 2 & $F_{2}\,S_{1}\,S_{2}\,\chi_{4}\,\eta_{4}$ & Z & 1 & 3 \\
$F_{2}\,S_{1}\,S_{2}\,\eta_{6}\,\psi_{2}$ & U & 2 & 2 & $F_{2}\,S_{1}\,\chi_{4}\,\eta_{2}\,\eta_{4}$ & Z & 1 & 2 & $F_{2}\,S_{1}\,\eta_{2}\,\eta_{6}\,\psi_{2}$ & U & 2 & 2 \\
$F_{2}\,S_{2}\,\chi_{4}\,\eta_{4}\,\psi_{1}$ & Z & 1 & 3 & $F_{2}\,S_{2}\,\eta_{1}\,\eta_{7}\,\psi_{1}$ & U & 2 & 2 & $F_{2}\,S_{2}\,\eta_{6}\,\psi_{1}\,\psi_{2}$ & U & 2 & 2 \\
$F_{2}\,\eta_{1}\,\eta_{3}\,\eta_{5}\,\psi_{3}$ & U & 2 & 1 & $F_{2}\,\eta_{1}\,\eta_{3}\,\eta_{7}\,\psi_{1}$ & U & 2 & 1 & $F_{4}\,S_{1}\,S_{2}\,\chi_{4}\,\eta_{4}$ & Z & 1 & 3 \\
$F_{4}\,S_{1}\,S_{2}\,\chi_{4}\,s_{4}$ & Z & 1 & 3 & $F_{4}\,S_{1}\,S_{3}\,\chi_{4}\,\eta_{4}$ & Z & 1 & 3 & $F_{4}\,S_{1}\,S_{3}\,\chi_{4}\,s_{4}$ & Z & 1 & 3 \\
$F_{4}\,S_{1}\,\chi_{4}\,\eta_{2}\,\eta_{4}$ & Z & 1 & 2 & $F_{4}\,S_{1}\,\eta_{2}\,\eta_{6}\,\psi_{2}$ & U & 2 & 2 & $F_{4}\,S_{2}\,\chi_{4}\,\eta_{4}\,\psi_{1}$ & Z & 1 & 3 \\
$F_{4}\,S_{2}\,\chi_{4}\,\psi_{1}\,s_{4}$ & Z & 1 & 3 & $F_{4}\,\eta_{1}\,\eta_{3}\,\eta_{5}\,\psi_{3}$ & U & 2 & 1 & $S_{1}\,S_{2}\,S_{3}\,\chi_{4}\,\eta_{4}$ & Z & 1 & 4 \\
$S_{1}\,S_{2}\,\chi_{4}\,\eta_{1}\,\eta_{4}$ & Z & 1 & 3 & $S_{1}\,S_{2}\,\chi_{4}\,\eta_{2}\,\eta_{4}$ & Z & 1 & 3 & $S_{1}\,S_{2}\,\chi_{4}\,\eta_{3}\,\eta_{4}$ & Z & 1 & 3 \\
$S_{1}\,S_{2}\,\chi_{4}\,\eta_{4}\,\psi_{2}$ & Z & 1 & 3 & $S_{1}\,S_{2}\,\chi_{4}\,\eta_{4}\,\psi_{3}$ & Z & 1 & 4 & $S_{1}\,S_{2}\,\chi_{4}\,\eta_{4}\,s_{4}$ & Z & 1 & 3 \\
$S_{1}\,S_{2}\,\eta_{1}\,\eta_{7}\,\psi_{1}$ & U & 2 & 2 & $S_{1}\,S_{2}\,\eta_{2}\,\eta_{6}\,\psi_{2}$ & U & 2 & 2 & $S_{1}\,S_{2}\,\eta_{3}\,\eta_{5}\,\psi_{3}$ & U & 2 & 3 \\
$S_{1}\,S_{3}\,\chi_{4}\,\eta_{1}\,\eta_{4}$ & Z & 1 & 3 & $S_{1}\,S_{3}\,\chi_{4}\,\eta_{2}\,\eta_{4}$ & Z & 1 & 3 & $S_{1}\,S_{3}\,\chi_{4}\,\eta_{4}\,\psi_{1}$ & Z & 1 & 3 \\
$S_{1}\,S_{3}\,\chi_{4}\,\eta_{4}\,s_{4}$ & Z & 1 & 3 & $S_{1}\,S_{3}\,\eta_{1}\,\eta_{7}\,\psi_{1}$ & U & 2 & 2 & $S_{1}\,S_{3}\,\eta_{2}\,\eta_{6}\,\psi_{2}$ & U & 2 & 3 \\
$S_{1}\,\chi_{4}\,\eta_{1}\,\eta_{2}\,\eta_{4}$ & Z & 1 & 2 & $S_{1}\,\chi_{4}\,\eta_{1}\,\eta_{3}\,\eta_{4}$ & Z & 1 & 2 & $S_{1}\,\chi_{4}\,\eta_{1}\,\eta_{4}\,\eta_{6}$ & Z & 1 & 2 \\
$S_{1}\,\chi_{4}\,\eta_{2}\,\eta_{3}\,\eta_{4}$ & Z & 1 & 2 & $S_{1}\,\chi_{4}\,\eta_{2}\,\eta_{4}\,\eta_{5}$ & Z & 1 & 2 & $S_{1}\,\chi_{4}\,\eta_{2}\,\eta_{4}\,\eta_{6}$ & Z & 1 & 2 \\
$S_{1}\,\chi_{4}\,\eta_{2}\,\eta_{4}\,\psi_{2}$ & Z & 1 & 3 & $S_{1}\,\chi_{4}\,\eta_{2}\,\eta_{4}\,\psi_{3}$ & Z & 1 & 3 & $S_{1}\,\chi_{4}\,\eta_{2}\,\eta_{4}\,s_{4}$ & Z & 1 & 2 \\
$S_{1}\,\eta_{1}\,\eta_{2}\,\eta_{6}\,\psi_{2}$ & U & 2 & 2 & $S_{1}\,\eta_{1}\,\eta_{3}\,\eta_{5}\,\psi_{3}$ & U & 2 & 2 & $S_{1}\,\eta_{1}\,\eta_{3}\,\eta_{7}\,\psi_{1}$ & U & 2 & 1 \\
$S_{1}\,\eta_{2}\,\eta_{3}\,\eta_{5}\,\psi_{3}$ & U & 2 & 2 & $S_{1}\,\eta_{2}\,\eta_{3}\,\eta_{6}\,\psi_{2}$ & U & 2 & 2 & $S_{1}\,\eta_{2}\,\eta_{4}\,\eta_{6}\,\psi_{2}$ & U & 2 & 3 \\
$S_{1}\,\eta_{2}\,\eta_{6}\,\psi_{1}\,\psi_{2}$ & U & 2 & 2 & $S_{1}\,\eta_{2}\,\eta_{6}\,\psi_{2}\,\psi_{3}$ & U & 2 & 3 & $S_{1}\,\eta_{2}\,\eta_{6}\,\psi_{2}\,s_{4}$ & U & 2 & 3 \\
$S_{2}\,\chi_{4}\,\eta_{1}\,\eta_{4}\,\psi_{1}$ & Z & 1 & 3 & $S_{2}\,\chi_{4}\,\eta_{2}\,\eta_{4}\,\psi_{1}$ & Z & 1 & 3 & $S_{2}\,\chi_{4}\,\eta_{4}\,\psi_{1}\,\psi_{2}$ & Z & 1 & 3 \\
$S_{2}\,\chi_{4}\,\eta_{4}\,\psi_{1}\,\psi_{3}$ & Z & 1 & 4 & $S_{2}\,\chi_{4}\,\eta_{4}\,\psi_{1}\,s_{4}$ & Z & 1 & 3 & $S_{2}\,\eta_{1}\,\eta_{2}\,\eta_{7}\,\psi_{1}$ & U & 2 & 2 \\
$S_{2}\,\eta_{1}\,\eta_{3}\,\eta_{5}\,\psi_{3}$ & U & 2 & 2 & $S_{2}\,\eta_{1}\,\eta_{4}\,\eta_{7}\,\psi_{1}$ & U & 2 & 3 & $S_{2}\,\eta_{1}\,\eta_{7}\,\psi_{1}\,\psi_{3}$ & U & 2 & 3 \\
$S_{2}\,\eta_{1}\,\eta_{7}\,\psi_{1}\,s_{4}$ & U & 2 & 3 & $S_{2}\,\eta_{2}\,\eta_{6}\,\psi_{1}\,\psi_{2}$ & U & 2 & 2 & $\chi_{4}\,\eta_{1}\,\eta_{2}\,\eta_{4}\,\psi_{1}$ & Z & 1 & 2 \\
$\chi_{4}\,\eta_{1}\,\eta_{4}\,\eta_{6}\,\psi_{1}$ & Z & 1 & 2 & $\eta_{1}\,\eta_{2}\,\eta_{3}\,\eta_{5}\,\psi_{3}$ & U & 2 & 1 & $\eta_{1}\,\eta_{2}\,\eta_{3}\,\eta_{7}\,\psi_{1}$ & U & 2 & 1 \\
$\eta_{1}\,\eta_{2}\,\eta_{4}\,\eta_{7}\,\psi_{1}$ & U & 2 & 2 & $\eta_{1}\,\eta_{2}\,\eta_{6}\,\eta_{7}\,\psi_{1}$ & U & 2 & 1 & $\eta_{1}\,\eta_{2}\,\eta_{6}\,\psi_{1}\,\psi_{2}$ & U & 2 & 2 \\
$\eta_{1}\,\eta_{3}\,\eta_{4}\,\eta_{5}\,\psi_{3}$ & U & 2 & 2 & $\eta_{1}\,\eta_{3}\,\eta_{5}\,\eta_{7}\,\psi_{1}$ & U & 2 & 1 & $\eta_{1}\,\eta_{3}\,\eta_{5}\,\psi_{1}\,\psi_{3}$ & U & 2 & 2 \\
$\eta_{1}\,\eta_{3}\,\eta_{5}\,\psi_{3}\,s_{4}$ & U & 2 & 2 &  &  &  &  &  &  &  &  \\*
\end{longtable}
\endgroup

\clearpage
\section{Models with a stable doublet without mass splitting}
\label{app:excluded}
Table~\ref{tab:excluded} lists the 77 models that satisfy all our requirements except DM viability: for every ordering of the masses, one of their stable states is an inert or vector-like doublet whose neutral component is neither split nor mixed with a singlet. Its $Z$-mediated scattering on nuclei excludes such a doublet as the dominant DM, but in some of these models it can be a strongly subdominant species, if its relic density is exponentially suppressed by processes involving the other DM particles~\cite{Yaguna:2021rds,Dominguez:2024gxh}. We test for the depletion mechanism of refs.~\cite{Yaguna:2021rds,Dominguez:2024gxh} by looking for a process that destroys a single doublet $D$, $D+X\to Y+Z$, where $X$ is another DM particle or an SM state and $Y$, $Z$ are dark states, with charges different from $\pm q_D$ (as is that of $X$), so that $q_D+q_X\equiv q_Y+q_Z\pmod N$. In the 57 models of part (a) of the table, for every ordering of the masses at least one stable unsplit doublet admits no such process: its number changes only through pair annihilation and coannihilation. The depletion mechanism of refs.~\cite{Yaguna:2021rds,Dominguez:2024gxh} is then not available, and we have not determined whether the relic fraction of the doublet could still lie below direct detection limits. An example is the $\Z4$ model $\chi_2\eta_1\eta_2$, in which $\eta_1$ is the only field with odd charge. In the 20 models of part (b), for some ordering of the masses every stable unsplit doublet admits such a process; this condition is necessary but not sufficient: it does not by itself guarantee an allowed coupling, an open threshold or a sufficient depletion, which depend on the masses and couplings and require a dedicated analysis.

\begingroup\footnotesize\setlength{\tabcolsep}{2.5pt}\setlength{\LTcapwidth}{\textwidth}
\begin{longtable}{@{}p{3.65cm}p{3.65cm}p{3.65cm}p{3.65cm}@{}}
\caption{Models that generate neutrino masses at one loop with an exact $\mathbb{Z}_N$ but contain, for every mass ordering, a stable doublet without a mass splitting. In the models of part (a), for every mass ordering some stable doublet has no single-doublet depletion process; in those of part (b), for some ordering every stable doublet has a charge-allowed one, which may suppress its abundance depending on the masses and couplings (see text).}\label{tab:excluded}\\
\toprule
\endfirsthead
\multicolumn{4}{@{}l}{\small\emph{Table~\ref{tab:excluded} (continued)}}\\[2pt]\toprule
\endhead
\bottomrule
\endfoot
\multicolumn{4}{@{}l}{\small (a) Some stable doublet has no single-doublet depletion process (57 models)}\\*[3pt]
\multicolumn{4}{@{}l}{$\mathbb{Z}_4$, three fields (1)}\\*[1pt]
$\chi_{2}\,\eta_{1}\,\eta_{2}$ &  &  &  \\*
\cmidrule{1-4}
\multicolumn{4}{@{}l}{$\mathbb{Z}_4$, four fields (4)}\\*[1pt]
$F_{1}\,\chi_{2}\,\eta_{1}\,\eta_{2}$ & $F_{2}\,\chi_{2}\,\eta_{1}\,\eta_{2}$ & $\chi_{2}\,\eta_{1}\,\eta_{2}\,\eta_{3}$ & $\chi_{2}\,\eta_{1}\,\eta_{2}\,s_{2}$ \\*
\cmidrule{1-4}
\multicolumn{4}{@{}l}{$\mathbb{Z}_4$, five fields (8)}\\*[1pt]
$F_{1}\,F_{2}\,\chi_{2}\,\eta_{1}\,\eta_{2}$ & $F_{1}\,F_{2}\,\chi_{2}\,\eta_{1}\,s_{2}$ & $F_{1}\,\chi_{2}\,\eta_{1}\,\eta_{2}\,\eta_{3}$ & $F_{1}\,\chi_{2}\,\eta_{1}\,\eta_{2}\,s_{2}$ \\
$F_{2}\,\chi_{2}\,\eta_{1}\,\eta_{2}\,\eta_{3}$ & $F_{2}\,\chi_{2}\,\eta_{1}\,\eta_{2}\,s_{2}$ & $F_{2}\,\chi_{2}\,\eta_{1}\,\eta_{3}\,s_{2}$ & $\chi_{2}\,\eta_{1}\,\eta_{2}\,\eta_{3}\,s_{2}$ \\*
\cmidrule{1-4}
\multicolumn{4}{@{}l}{$\mathbb{Z}_6$, four fields (3)}\\*[1pt]
$\chi_{3}\,\eta_{1}\,\eta_{3}\,\eta_{5}$ & $\chi_{3}\,\eta_{2}\,\eta_{3}\,\eta_{4}$ & $\eta_{1}\,\eta_{2}\,\eta_{4}\,\psi_{2}$ &  \\*
\cmidrule{1-4}
\multicolumn{4}{@{}l}{$\mathbb{Z}_6$, five fields (14)}\\*[1pt]
$F_{1}\,\chi_{3}\,\eta_{1}\,\eta_{3}\,\eta_{5}$ & $F_{1}\,\eta_{1}\,\eta_{2}\,\eta_{4}\,\psi_{2}$ & $F_{2}\,S_{2}\,\eta_{1}\,\eta_{4}\,\psi_{2}$ & $F_{2}\,S_{2}\,\eta_{4}\,\eta_{5}\,\psi_{2}$ \\
$F_{2}\,\chi_{3}\,\eta_{2}\,\eta_{3}\,\eta_{4}$ & $F_{2}\,\eta_{1}\,\eta_{2}\,\eta_{4}\,\psi_{2}$ & $F_{2}\,\eta_{2}\,\eta_{4}\,\eta_{5}\,\psi_{2}$ & $F_{3}\,\chi_{3}\,\eta_{1}\,\eta_{3}\,\eta_{5}$ \\
$F_{3}\,\chi_{3}\,\eta_{2}\,\eta_{3}\,\eta_{4}$ & $F_{3}\,\chi_{3}\,\eta_{2}\,\eta_{4}\,s_{3}$ & $S_{2}\,\eta_{1}\,\eta_{2}\,\eta_{4}\,\psi_{2}$ & $\chi_{3}\,\eta_{1}\,\eta_{3}\,\eta_{5}\,s_{3}$ \\
$\chi_{3}\,\eta_{2}\,\eta_{3}\,\eta_{4}\,s_{3}$ & $\eta_{1}\,\eta_{2}\,\eta_{4}\,\eta_{5}\,\psi_{2}$ &  &  \\*
\cmidrule{1-4}
\multicolumn{4}{@{}l}{$\mathbb{Z}_8$, four fields (3)}\\*[1pt]
$\chi_{4}\,\eta_{1}\,\eta_{2}\,\eta_{4}$ & $\chi_{4}\,\eta_{1}\,\eta_{4}\,\eta_{6}$ & $\eta_{1}\,\eta_{2}\,\eta_{6}\,\psi_{2}$ &  \\*
\cmidrule{1-4}
\multicolumn{4}{@{}l}{$\mathbb{Z}_8$, five fields (24)}\\*[1pt]
$F_{1}\,\chi_{4}\,\eta_{1}\,\eta_{2}\,\eta_{4}$ & $F_{1}\,\chi_{4}\,\eta_{1}\,\eta_{4}\,\eta_{6}$ & $F_{1}\,\eta_{1}\,\eta_{2}\,\eta_{6}\,\psi_{2}$ & $F_{2}\,S_{2}\,\eta_{3}\,\eta_{6}\,\psi_{2}$ \\
$F_{2}\,\chi_{4}\,\eta_{1}\,\eta_{2}\,\eta_{4}$ & $F_{2}\,\chi_{4}\,\eta_{2}\,\eta_{3}\,\eta_{4}$ & $F_{2}\,\eta_{1}\,\eta_{2}\,\eta_{6}\,\psi_{2}$ & $F_{2}\,\eta_{2}\,\eta_{3}\,\eta_{6}\,\psi_{2}$ \\
$F_{4}\,\chi_{4}\,\eta_{1}\,\eta_{2}\,\eta_{4}$ & $F_{4}\,\chi_{4}\,\eta_{1}\,\eta_{4}\,\eta_{6}$ & $F_{4}\,\eta_{1}\,\eta_{2}\,\eta_{6}\,\psi_{2}$ & $S_{2}\,\chi_{4}\,\eta_{1}\,\eta_{2}\,\eta_{4}$ \\
$S_{2}\,\chi_{4}\,\eta_{1}\,\eta_{4}\,\eta_{6}$ & $S_{2}\,\chi_{4}\,\eta_{1}\,\eta_{4}\,\eta_{7}$ & $S_{2}\,\eta_{1}\,\eta_{2}\,\eta_{6}\,\psi_{2}$ & $\chi_{4}\,\eta_{1}\,\eta_{2}\,\eta_{4}\,\eta_{6}$ \\
$\chi_{4}\,\eta_{1}\,\eta_{2}\,\eta_{4}\,\eta_{7}$ & $\chi_{4}\,\eta_{1}\,\eta_{2}\,\eta_{4}\,\psi_{2}$ & $\chi_{4}\,\eta_{1}\,\eta_{2}\,\eta_{4}\,s_{4}$ & $\chi_{4}\,\eta_{1}\,\eta_{4}\,\eta_{6}\,\psi_{2}$ \\
$\chi_{4}\,\eta_{1}\,\eta_{4}\,\eta_{6}\,s_{4}$ & $\eta_{1}\,\eta_{2}\,\eta_{4}\,\eta_{6}\,\psi_{2}$ & $\eta_{1}\,\eta_{2}\,\eta_{6}\,\eta_{7}\,\psi_{2}$ & $\eta_{1}\,\eta_{2}\,\eta_{6}\,\psi_{2}\,s_{4}$ \\*
\midrule\midrule
\multicolumn{4}{@{}l}{\small (b) Charge-allowed depletion process for every stable doublet (20 models)}\\*[3pt]
\multicolumn{4}{@{}l}{$\mathbb{Z}_6$, four fields (1)}\\*[1pt]
$\chi_{3}\,\eta_{1}\,\eta_{2}\,\eta_{3}$ &  &  &  \\*
\cmidrule{1-4}
\multicolumn{4}{@{}l}{$\mathbb{Z}_6$, five fields (9)}\\*[1pt]
$F_{1}\,\chi_{3}\,\eta_{1}\,\eta_{2}\,\eta_{3}$ & $F_{1}\,\chi_{3}\,\eta_{2}\,\eta_{3}\,\eta_{4}$ & $F_{2}\,\chi_{3}\,\eta_{1}\,\eta_{2}\,\eta_{3}$ & $F_{2}\,\chi_{3}\,\eta_{1}\,\eta_{3}\,\eta_{5}$ \\
$F_{3}\,\chi_{3}\,\eta_{1}\,\eta_{2}\,\eta_{3}$ & $F_{3}\,\eta_{1}\,\eta_{2}\,\eta_{4}\,\psi_{2}$ & $\chi_{3}\,\eta_{1}\,\eta_{2}\,\eta_{3}\,\eta_{4}$ & $\chi_{3}\,\eta_{1}\,\eta_{2}\,\eta_{3}\,\eta_{5}$ \\
$\chi_{3}\,\eta_{1}\,\eta_{2}\,\eta_{3}\,s_{3}$ &  &  &  \\*
\cmidrule{1-4}
\multicolumn{4}{@{}l}{$\mathbb{Z}_8$, five fields (10)}\\*[1pt]
$F_{1}\,\chi_{4}\,\eta_{2}\,\eta_{3}\,\eta_{4}$ & $F_{1}\,\chi_{4}\,\eta_{3}\,\eta_{4}\,\eta_{6}$ & $F_{1}\,\eta_{2}\,\eta_{5}\,\eta_{6}\,\psi_{2}$ & $S_{2}\,\chi_{4}\,\eta_{1}\,\eta_{3}\,\eta_{4}$ \\
$\chi_{4}\,\eta_{1}\,\eta_{2}\,\eta_{3}\,\eta_{4}$ & $\chi_{4}\,\eta_{1}\,\eta_{2}\,\eta_{4}\,\eta_{5}$ & $\chi_{4}\,\eta_{1}\,\eta_{3}\,\eta_{4}\,\eta_{5}$ & $\chi_{4}\,\eta_{1}\,\eta_{4}\,\eta_{5}\,\eta_{6}$ \\
$\eta_{1}\,\eta_{2}\,\eta_{3}\,\eta_{6}\,\psi_{2}$ & $\eta_{1}\,\eta_{2}\,\eta_{5}\,\eta_{6}\,\psi_{2}$ &  &  \\*
\end{longtable}
\endgroup


\bibliographystyle{JHEP}
\bibliography{references}

\end{document}